\pdfoutput=1
\documentclass[11pt]{article}
\usepackage[T1]{fontenc}
\usepackage[utf8]{inputenc}
\usepackage{lmodern}
\usepackage{textcomp}
\usepackage[margin=1in]{geometry}
\usepackage{microtype}
\usepackage{amsmath}
\usepackage{graphicx}
\usepackage{booktabs}
\usepackage{longtable}
\usepackage{array}
\usepackage[font=small,labelfont=bf]{caption}
\usepackage{xcolor}
\usepackage{xurl}
\usepackage[colorlinks=true,linkcolor=blue!50!black,urlcolor=blue!50!black,citecolor=blue!50!black]{hyperref}
\DeclareUnicodeCharacter{2192}{\ensuremath{\rightarrow}}
\DeclareUnicodeCharacter{2212}{\ensuremath{-}}
\DeclareUnicodeCharacter{00B7}{\ensuremath{\cdot}}
\DeclareUnicodeCharacter{00D7}{\ensuremath{\times}}
\DeclareUnicodeCharacter{00F7}{\ensuremath{\div}}
\DeclareUnicodeCharacter{00B1}{\ensuremath{\pm}}
\DeclareUnicodeCharacter{03C1}{\ensuremath{\rho}}
\DeclareUnicodeCharacter{03A3}{\ensuremath{\Sigma}}
\DeclareUnicodeCharacter{0394}{\ensuremath{\Delta}}
\DeclareUnicodeCharacter{00BD}{\ensuremath{\tfrac{1}{2}}}
\DeclareUnicodeCharacter{00B2}{\ensuremath{^{2}}}
\DeclareUnicodeCharacter{00B3}{\ensuremath{^{3}}}
\DeclareUnicodeCharacter{00B0}{\textdegree}
\providecommand{\tightlist}{\setlength{\itemsep}{0pt}\setlength{\parskip}{0pt}}
\hypersetup{pdftitle={Coast to Coast: EV vs. Gasoline Road-Trip Times},pdfauthor={Bryan Dixon}}

\title{Coast to Coast: EV vs.\ Gasoline Road-Trip Times\\[0.3em]
\large A simulation study of six matched EV and gasoline pairs on a San Francisco to New York drive}
\author{Bryan Dixon\\
Department of Computer Science\\
California State University, Chico\\
\href{mailto:bcdixon@csuchico.edu}{\texttt{bcdixon@csuchico.edu}}}
\date{December 2026}

\begin{document}
\maketitle
\begin{abstract}
Driven straight through, the six EVs studied take 8--15 hours longer than matched gasoline vehicles to cross the US, 10.0 hours (25\%) longer on average at 77 °F. On a schedule of 10 hours a day, that gap shrinks to one extra night for five of the six EVs and two for the Lightning, with or without overnight charging. We simulated a 2,911-mile San Francisco to New York drive for six EV and gasoline pairs: a sedan, two compact SUVs, an adventure SUV and two pickups. EVs were planned by a charging-aware route planner over real DC fast chargers, using each vehicle's charging curve and a physics energy model. Gasoline vehicles drove the same route with the same road-load physics, a fitted engine model and 135,829 real fuel stations.

We varied ambient temperature (19, 50, 77 and 100 °F), speed (the limit, 5 and 10 mph over), towing (none, a 1,540 lb teardrop and a 5,950 lb travel trailer) and daily driving limits (8 and 10 hours). Cold widened the average gap to 14.6 hours. Towing a travel trailer at 19 °F widened it to 30--35 hours for the electric pickups, about 1.7 times the gas truck's time. The gap tracked each EV's energy use per mile and the shape of its charging curve. At AAA's average public charging prices, the EVs' energy also cost 21--59\% more than the gas vehicles' fuel at 77 °F; they would break even at \$0.26--0.34 per kWh. In seasonal runs with each month's typical weather and wind, all eleven EVs tested were fastest in July and slowest in January, and their order barely changed.

Replaying a real 65-day, 10,000-mile trip in a 2019 Model 3 reproduced the energy charged to within 1.4\%, and showed that an optimistic, unmeasured charging curve understates charging time by almost half.
\end{abstract}

\section{Introduction}

The question drivers ask about EV road trips is how much longer they take than a gas car, and the answer depends on conditions most comparisons leave out. Published comparisons usually report one EV's charging stops on one trip, or quote range and peak charging power. Neither isolates the difference against a comparable gasoline vehicle on the same route and day.

This study answers four questions with a controlled simulation:

\begin{enumerate}
\def\labelenumi{\arabic{enumi}.}
\tightlist
\item
  How much longer does each EV take than a matched gas vehicle, driving straight through?
\item
  How do temperature, speed and towing change that gap?
\item
  How many extra nights does it add when driving is capped at 8 or 10 hours a day?
\item
  Which vehicle properties explain the differences between pairs?
\end{enumerate}

Each EV and its counterpart drive the same route under identical conditions, so differences come from the vehicles and their refueling, not the trip.

\subsection{Related work}

\textbf{EV travel time against gasoline.} The closest precedent is Starner {[}1{]}, who simulated more than 30,000 matched electric and gasoline routes across the contiguous US and found the median electric trip 13.1\% longer, with the gap growing on trips over 400 miles. That work used nominal conditions only. Pencheva et al.~{[}2{]} drove a 2,984 km route across Europe in an EV and logged about 18.5 hours of charging breaks in 106 hours, but measured no gasoline baseline. NREL's national infrastructure analysis {[}3{]} showed that a few hundred corridor fast-charging stations could make intercity electric travel feasible, without quantifying its time cost.

\textbf{Charging-aware routing.} Baum et al.~{[}4{]} give the algorithmic basis for planners like the one used here, finding the fastest feasible route including charging stops whose power varies. Montoya et al.~{[}5{]} showed that assuming linear charging produces infeasible or costly routes, which is why this study uses measured nonlinear curves. Work on station placement {[}6{]} and on coordinating charging among drivers {[}7{]} addresses network design and queueing, which this study does not model.

\textbf{Energy use, temperature and climate control.} Physics-based consumption models such as VT-CPEM {[}8{]} predict EV energy within about 6\% and attribute up to 24\% added consumption to heating. Regional studies show cold cutting range sharply: Yuksel and Michalek {[}9{]} found coldest-day range in a Nissan Leaf falling from about 70 miles on the Pacific coast to under 45 in the Upper Midwest, and AAA's dynamometer tests {[}10{]} measured a 41\% range loss at 20 °F with the heater on. Humphries and Loiselle-Lapointe {[}11{]} found a heat pump preserved 1--15\% more range than resistive heating in a Model 3, with less benefit at the coldest temperatures. Practitioner tools apply similar factors directly: Travis Ketchum's Rivian range calculator {[}20{]} scales EPA range by fixed, compounding reductions for speed (about 10\% at 70 mph and 28\% at 80 mph) and cold (13\% at 20 °F to 38\% at 0 °F).

\textbf{Charging curves.} Clar-Garcia et al.~{[}12{]} measured fast-charging curves for 62 EVs and found that holding high power across a wide charge window matters more than peak power for long trips, and that cold weather raised the optimal number of stops by about 40\%. This study extends that finding to door-to-door time against gasoline.

\textbf{Towing.} Instrumented tests of the F-150 Lightning at Argonne {[}13{]} and by the Virginia Transportation Research Council {[}14{]} found towing raises energy use sharply, cutting range by 50--70\%. Both report energy and range, not trip time or a gasoline comparison.

\textbf{Gasoline fuel models.} Oak Ridge measurements across 74 vehicles {[}15{]} show fuel economy falling steadily above 50 mph. Power-based fuel models {[}16{]} and Willans-line formulations fitted to EPA road-load data {[}17{]} underlie the gasoline model here, which uses the same road-load physics as the EV model.

\textbf{Charger reliability.} Rempel et al.~{[}18{]} found only 73\% of 655 open fast-charging ports in the San Francisco Bay Area working, and J.D. Power {[}19{]} reported 19\% of public charging visits failing in 2024. This study assumes every charger works, so its EV times are a lower bound.

\textbf{Gaps addressed.} No prior study compares matched electric and gasoline vehicles across the US while varying temperature, speed, towing and daily schedules on the real fast-charging network, with the same physics for both. None ties charging-curve shape to the electric time penalty against gasoline, and none turns the hours gap into extra nights on the road with and without overnight charging.

\section{Methods}

Every run plans one EV and one gas vehicle over the same fastest route from San Francisco to New York (2,911 miles by road for the gas vehicle; 2,924--2,962 miles for the EVs, including detours to chargers, and up to 3,089 with the travel trailer in the cold). All runs use version 1.20.0 of the planner's model, except the Model Y's April wind runs in the Seasons section, which were made on version 1.15.0; section B.7 lists what changed since the first version of this paper.

\subsection{Vehicle pairs}

Each EV is paired with the gasoline vehicle most often compared against it.

\begin{center}\small
\begin{tabular}{@{}>{\raggedright\arraybackslash}p{0.173\dimexpr\linewidth-10\tabcolsep\relax}>{\raggedright\arraybackslash}p{0.308\dimexpr\linewidth-10\tabcolsep\relax}>{\raggedright\arraybackslash}p{0.308\dimexpr\linewidth-10\tabcolsep\relax}>{\raggedleft\arraybackslash}p{0.115\dimexpr\linewidth-10\tabcolsep\relax}>{\raggedleft\arraybackslash}p{0.096\dimexpr\linewidth-10\tabcolsep\relax}@{}}
\toprule
\textbf{Segment} & \textbf{EV} & \textbf{Gas vehicle} & \textbf{Gas EPA highway} & \textbf{Gas tank} \\
\midrule
Sedan & Tesla Model 3 Long Range AWD (2025), EPA 346 mi & BMW 330i xDrive (2024) & 33 mpg & 15.6 gal \\
Compact SUV & Tesla Model Y Long Range AWD (2025), EPA 311 mi & Toyota RAV4 AWD (2025) & 33 mpg & 14.5 gal \\
Compact SUV & Hyundai Ioniq 5 AWD, 19 in (2027), EPA 290 mi & Hyundai Tucson AWD (2025) & 30 mpg & 14.3 gal \\
Adventure SUV & Rivian R2 Performance, 21 in (2027), EPA 330 mi & Ford Bronco Sport Badlands 2.0 (2025) & 27 mpg & 16.0 gal \\
Mid-size pickup & Rivian R1T Performance (2027): tri-motor, 140 kWh Max pack; 22 in wheels, 275/50R22 Pirelli all-season tires; EPA range 371 mi for this configuration; Conserve mode without a trailer & Toyota Tacoma 4WD 2.4T (2025) & 24 mpg & 21.1 gal \\
Full-size pickup & Ford F-150 Lightning Extended Range (2025), EPA 320 mi & Ford F-150 3.5 EcoBoost 4WD (2025) & 24 mpg & 26.0 gal \\
\bottomrule
\end{tabular}
\end{center}

Wheels and tires are those of the EPA rating each EV profile is calibrated to: 19 in for the Ioniq 5, 21 in for the R2, and 22 in for the R1T. The R1T Performance is offered on three wheel and tire setups, which EPA rates separately: 22 in wheels with 275/50R22 all-season tires (371 mi), 20 in wheels with all-season tires (348 mi) and 20 in wheels with all-terrain tires (329 mi). The study uses the 22 in setup, the longest-range one, and every R1T result in this paper is for it. The EPA entries for the two Teslas and the Lightning don't name a wheel size, so the table gives each EV's rated range to pin down the configuration.

When towing, both electric pickups are compared with the gas F-150, since the R1T's 11,000 lb rating far exceeds the Tacoma's. The R2 (rated for 4,400 lb), Model Y (3,500 lb) and Ioniq 5 (2,000 lb) tow only the teardrop, against the Bronco Sport, RAV4 and Tucson towing the same. Most RAV4 trims are rated for 1,500 lb, just under the teardrop's weight, so that comparison stands in for the Adventure and TRD Off-Road trims, rated for 3,500 lb.

Without a trailer, the R1T runs in Rivian's Conserve mode. On the tri-motor, Conserve disconnects the two rear motors when demand is low, typically at highway speed, and reconnects them automatically when more power is needed; owners also report that it lowers the truck at highway speed. It's the setting an owner would choose for range on a highway trip. When towing, Rivian trucks use a separate tow mode, so the towing runs use the truck's default All-Purpose settings plus the trailer. In the model, Conserve uses about 15\% less energy than All-Purpose: EPA rates these trucks on an even blend of the two modes, and the split comes from Rivian's published Conserve-mode range (405 miles for the 2025 tri-motor Max, against EPA's 371), with about 5\% less drag from the lower ride height. None of the other EVs has a comparable mode in the study. Section 3.1 also reports the R1T in All-Purpose mode for comparison.

\subsection{EV model}

EVs are planned by the trip planner at \href{https://evroadtripplanner.com}{evroadtripplanner.com}, using its public vehicle profiles.

\begin{itemize}
\tightlist
\item
  \textbf{Energy:} a physics model of rolling resistance, aerodynamic drag with air density set by temperature and elevation, elevation change, drivetrain losses, cabin heating or cooling (with or without a heat pump) and cold-weather efficiency loss. Each profile is calibrated to its EPA highway consumption.
\item
  \textbf{Charging:} real DC fast chargers along the route, filtered by each vehicle's connectors and adapters. Superchargers that the US Department of Energy's station data marks ``Open to Teslas only'' (about 1,000 of some 3,700 US Supercharger sites) are used only by the Teslas. Charge time follows each vehicle's state-of-charge charging curve, plus 5 minutes per stop.
\item
  \textbf{Trip settings:} departure at 90\% charge, a 10\% arrival reserve and highway speed set to the limit plus the run's offset.
\item
  \textbf{Charging curves:} each EV's curve gives charging power at every state of charge, warm and preconditioned. Each is checked against its source's measured 10--80\% time:

  \begin{itemize}
  \tightlist
  \item
    \textbf{Model 3 Long Range (2024--25):} EVKX's measured curve on a V3 Supercharger. 249 kW peak at 10--15\%, 184 kW at 30\%, 96 kW at 50\%, 45 kW at 80\%; 32.3 minutes for 10--80\% (28--32 measured by electrive and Out of Spec).
  \item
    \textbf{Model Y Long Range (2025):} the average of Fastned's and EVKX's measured curves, which agree within a few kW. About 222 kW at 10\%, 104 kW at 50\%, 47 kW at 80\%; 32.1 minutes for 10--80\% (about 30 in electrive's test).
  \item
    \textbf{Ioniq 5 AWD, 84 kWh (2025--27):} Fastned's measured curve, with EVKX's above 82\%. It climbs to 263 kW at 51\%, steps down to 210 kW at 53\%, then 167 kW at 70\% and 81 kW at 80\%; 16.8 minutes for 10--80\% (Hyundai: 18).
  \item
    \textbf{R2 Performance:} State of Charge's measured 10--80\% session. 226 kW peak near 30\%, about 145 kW at 50\%, 68 kW at 80\%; 26.2 minutes (26.9 measured). Above 80\% is estimated from a 0--100\% session.
  \item
    \textbf{R1T Performance, Max pack:} no full measured curve is published. Fitted to Rivian's 215 kW peak, the reported 38-minute 10--80\% time and an owner's log showing over 200 kW from 20--55\%.
  \item
    \textbf{F-150 Lightning Extended Range:} fitted to a measured 10--80\% session on Ford's current software. Over 170 kW at 10\%, a 182 kW peak near 25\%, 125 kW at 50\%, 72 kW at 80\%; 41.0 minutes (39.5 measured, and 42.0 on a 2025 truck). Above 80\% is from InsideEVs' measured charging rates.
  \end{itemize}
\end{itemize}

\subsection{Gasoline model}

Gas vehicles drive the same route profile (speed, grade, elevation and distance in 2 km segments) with the same road-load physics: rolling resistance, drag adjusted for temperature and elevation, and grade. Fuel power follows a Willans line, a fixed engine friction load plus wheel power at 36\% efficiency. The friction load is fitted so each vehicle burns its EPA highway figure at 65 mph on flat ground at 68 °F. Cold applies the same drivetrain penalty as the EVs; heat adds air-conditioning load on the engine; cabin heating costs nothing.

\subsection{Fuel stations}

All 135,829 \texttt{amenity=fuel} locations in North America were extracted from OpenStreetMap; 1,373 lie within 1 km of the route, and the longest gap between them is 66 miles. Each vehicle refuels at the last station before dropping below 15\% of its tank. A stop takes 10 minutes; a second total uses 15 minutes.

\subsection{Daily driving limits}

Days are cut at 8 or 10 hours of driving plus stops, as the planner does by default. A stop that would run past the limit moves to the next morning, and a drive is split mid-leg. Two EV schedules are compared:

\begin{itemize}
\tightlist
\item
  \textbf{No hotel charging:} the straight-through plan is cut into days.
\item
  \textbf{Hotel charging:} each day is planned again from the previous night's stop, leaving at 100\%. This assumes a charger at every overnight stop, and is run at the 10-hour limit.
\end{itemize}

\subsection{Conditions}

\begin{center}\small
\begin{tabular}{@{}>{\raggedright\arraybackslash}p{0.439\dimexpr\linewidth-4\tabcolsep\relax}>{\raggedright\arraybackslash}p{0.561\dimexpr\linewidth-4\tabcolsep\relax}@{}}
\toprule
\textbf{Factor} & \textbf{Levels} \\
\midrule
Ambient temperature & 19, 50, 77, 100 °F (−7, 10, 25, 38 °C) \\
Speed over the limit & 5 mph (all runs); 0 and 10 mph at 77 °F for the Model 3 and R1T pairs \\
Towing, at up to 65 mph & none; teardrop (\textasciitilde{}1,540 lb); travel trailer (\textasciitilde{}5,950 lb) \\
Daily limit & none, 8 h, 10 h \\
\bottomrule
\end{tabular}
\end{center}

This gives 56 runs: 24 without a trailer at 5 mph over, 4 speed runs and 28 towing runs.

The R1T's six no-trailer runs were repeated in its default All-Purpose mode for comparison (section 3.1). A separate set of 88 runs drives eleven EVs in each season's typical weather and wind (section 3.8).

\subsection{Energy and fuel costs}

Costs use AAA's state and metro averages as of December 13, 2026. Energy and fuel are priced where they are used along the route, since both the EVs' charging stops and the gas vehicles' fuel stops are spread fairly evenly along it.

\begin{itemize}
\tightlist
\item
  \textbf{EV energy:} the physics model's energy for each 2 km segment of the route, plus the energy to warm or cool the pack before each of the run's charging stops, divided by 0.90 for charger and battery losses. Each segment is priced at AAA's average charging price for its state, \$0.34--0.48 per kWh along this route. AAA's average covers all public charging (Level 1, Level 2 and DC fast); it publishes no fast-charging-only figure.
\item
  \textbf{Gasoline:} each segment's fuel, priced at AAA's average for regular gasoline in its metro area where AAA lists one (47\% of route miles), and at the state average elsewhere. AAA shows county averages only as shading on a map, so metro averages are the finest level available.
\item
  \textbf{Break-even price:} the charging price at which the EV's energy would cost the same as the gas vehicle's fuel.
\end{itemize}

\section{Results}

\subsection{Straight through}

At 77 °F and 5 mph over, every EV takes longer than its counterpart, from 7.8 hours for the Ioniq 5 to 14.9 hours for the F-150 Lightning. The gas vehicles all finish in 39.3--39.8 hours with 6--9 fuel stops; the EVs need 22--29 charging stops.

\begin{center}\small
\begin{tabular}{@{}>{\raggedright\arraybackslash}p{0.245\dimexpr\linewidth-16\tabcolsep\relax}>{\raggedleft\arraybackslash}p{0.085\dimexpr\linewidth-16\tabcolsep\relax}>{\raggedleft\arraybackslash}p{0.094\dimexpr\linewidth-16\tabcolsep\relax}>{\raggedleft\arraybackslash}p{0.142\dimexpr\linewidth-16\tabcolsep\relax}>{\raggedleft\arraybackslash}p{0.094\dimexpr\linewidth-16\tabcolsep\relax}>{\raggedleft\arraybackslash}p{0.113\dimexpr\linewidth-16\tabcolsep\relax}>{\raggedleft\arraybackslash}p{0.113\dimexpr\linewidth-16\tabcolsep\relax}>{\raggedleft\arraybackslash}p{0.113\dimexpr\linewidth-16\tabcolsep\relax}@{}}
\toprule
\textbf{Pair} & \textbf{EV time} & \textbf{Gas time} & \textbf{EV extra} & \textbf{EV stops} & \textbf{EV charging time} & \textbf{EV energy use} & \textbf{Gas economy} \\
\midrule
Ioniq 5 vs Tucson & 47.5 h & 39.7 h & +7.8 h (20\%) & 28 & 7.8 h & 380 Wh/mi & 27.8 mpg \\
R1T (Conserve) vs Tacoma & 48.2 h & 39.5 h & +8.7 h (22\%) & 22 & 8.9 h & 456 Wh/mi & 21.5 mpg \\
R2 vs Bronco Sport & 49.0 h & 39.8 h & +9.2 h (23\%) & 29 & 9.4 h & 373 Wh/mi & 24.5 mpg \\
Model 3 vs 330i & 48.7 h & 39.5 h & +9.2 h (23\%) & 28 & 9.1 h & 291 Wh/mi & 31.7 mpg \\
Model Y vs RAV4 & 49.9 h & 39.7 h & +10.2 h (26\%) & 29 & 10.4 h & 326 Wh/mi & 30.0 mpg \\
Lightning vs F-150 & 54.2 h & 39.3 h & +14.9 h (38\%) & 28 & 14.4 h & 573 Wh/mi & 20.9 mpg \\
\bottomrule
\end{tabular}
\end{center}

Using 15-minute fuel stops instead of 10 adds 0.5--0.8 hours to each gas time, narrowing the gap by the same amount.

\textbf{R1T drive mode.} The R1T's no-trailer runs were also run in Rivian's default All-Purpose mode. Conserve mode cuts its energy use 16--18\% and its gap by 2.1--3.9 hours, and at 19 °F it saves a night on a 10-hour schedule with hotel charging. Its large pack also gives it the fewest charging stops of any EV, 22 at 77 °F.

\begin{center}\small
\begin{tabular}{@{}>{\raggedright\arraybackslash}p{0.236\dimexpr\linewidth-12\tabcolsep\relax}>{\raggedleft\arraybackslash}p{0.169\dimexpr\linewidth-12\tabcolsep\relax}>{\raggedleft\arraybackslash}p{0.191\dimexpr\linewidth-12\tabcolsep\relax}>{\raggedleft\arraybackslash}p{0.135\dimexpr\linewidth-12\tabcolsep\relax}>{\raggedleft\arraybackslash}p{0.135\dimexpr\linewidth-12\tabcolsep\relax}>{\raggedleft\arraybackslash}p{0.135\dimexpr\linewidth-12\tabcolsep\relax}@{}}
\toprule
\textbf{R1T at} & \textbf{Time, All-Purpose → Conserve} & \textbf{Gap to the Tacoma} & \textbf{Charging stops} & \textbf{Energy use (Wh/mi)} & \textbf{Nights at 10 h, hotel charging} \\
\midrule
19 °F, +5 mph & 56.1 → 52.2 h & +16.3 → +12.4 h & 34 → 29 & 724 → 607 & 5 → 4 \\
50 °F, +5 mph & 51.8 → 49.2 h & +12.3 → +9.7 h & 29 → 23 & 605 → 498 & 4 → 4 \\
77 °F, +5 mph & 50.6 → 48.2 h & +11.1 → +8.7 h & 28 → 22 & 551 → 456 & 4 → 4 \\
100 °F, +5 mph & 51.6 → 49.1 h & +12.1 → +9.6 h & 29 → 24 & 581 → 485 & 4 → 4 \\
77 °F, at the limit & 52.1 → 50.0 h & +9.9 → +7.8 h & 24 → 21 & 508 → 419 & – \\
77 °F, +10 mph & 49.5 → 46.7 h & +12.2 → +9.4 h & 29 → 24 & 601 → 493 & – \\
\bottomrule
\end{tabular}
\end{center}

\subsection{Temperature}

Cold widens every gap, and heat widens it a little (Figure 1). Averaged over the six pairs, the EV's extra time is 14.6 hours at 19 °F, 11.2 at 50 °F, 10.0 at 77 °F and 11.0 at 100 °F. Gas times barely move with temperature (39.3--40.0 hours), so the change is almost all on the EV side: energy use rises 32--36\% from 77 to 19 °F, and charging time rises with it.

\begin{figure}[t]
\centering
\includegraphics[width=\linewidth]{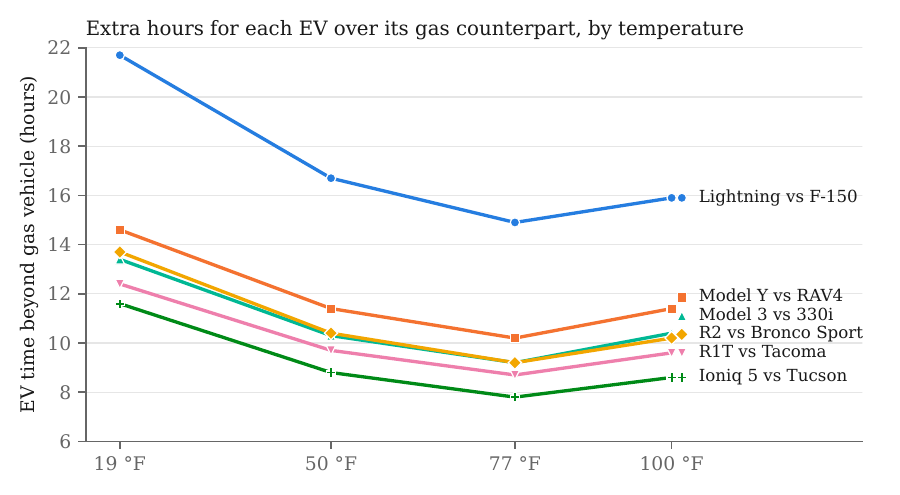}
\caption{The Ioniq 5 has the smallest gap and the Lightning the largest at every temperature; the R1T is second-smallest, and the R2 and Model 3 stay within 0.3 hours of each other. The Lightning's gap is about 1.9 times the Ioniq 5's throughout.}
\label{fig:1}
\end{figure}

\subsection{Speed}

Driving faster uses more energy in both vehicles, and the EV's gap grows by about 1.6 hours from the speed limit to 10 mph over.

\begin{center}\small
\begin{tabular}{@{}>{\raggedright\arraybackslash}p{0.280\dimexpr\linewidth-14\tabcolsep\relax}>{\raggedright\arraybackslash}p{0.151\dimexpr\linewidth-14\tabcolsep\relax}>{\raggedleft\arraybackslash}p{0.097\dimexpr\linewidth-14\tabcolsep\relax}>{\raggedleft\arraybackslash}p{0.108\dimexpr\linewidth-14\tabcolsep\relax}>{\raggedleft\arraybackslash}p{0.108\dimexpr\linewidth-14\tabcolsep\relax}>{\raggedleft\arraybackslash}p{0.129\dimexpr\linewidth-14\tabcolsep\relax}>{\raggedleft\arraybackslash}p{0.129\dimexpr\linewidth-14\tabcolsep\relax}@{}}
\toprule
\textbf{Pair} & \textbf{Speed} & \textbf{EV time} & \textbf{Gas time} & \textbf{EV extra} & \textbf{EV energy use} & \textbf{Gas economy} \\
\midrule
Model 3 vs 330i & at the limit & 50.6 h & 42.1 h & +8.5 h & 270 Wh/mi & 32.6 mpg \\
Model 3 vs 330i & +5 mph & 48.7 h & 39.5 h & +9.2 h & 291 Wh/mi & 31.7 mpg \\
Model 3 vs 330i & +10 mph & 47.3 h & 37.2 h & +10.1 h & 316 Wh/mi & 30.7 mpg \\
R1T (Conserve) vs Tacoma & at the limit & 50.0 h & 42.2 h & +7.8 h & 419 Wh/mi & 23.1 mpg \\
R1T (Conserve) vs Tacoma & +5 mph & 48.2 h & 39.5 h & +8.7 h & 456 Wh/mi & 21.5 mpg \\
R1T (Conserve) vs Tacoma & +10 mph & 46.7 h & 37.3 h & +9.4 h & 493 Wh/mi & 20.0 mpg \\
\bottomrule
\end{tabular}
\end{center}

Driving faster still gets both vehicles there sooner: the EV's extra charging is smaller than the time saved on the road.

\subsection{Days on the road}

With a 10-hour daily limit, the gas vehicles need 3 nights at every temperature. The EVs need one or two more.

\begin{center}\small
\begin{tabular}{@{}>{\raggedright\arraybackslash}p{0.333\dimexpr\linewidth-10\tabcolsep\relax}>{\raggedleft\arraybackslash}p{0.205\dimexpr\linewidth-10\tabcolsep\relax}>{\raggedleft\arraybackslash}p{0.154\dimexpr\linewidth-10\tabcolsep\relax}>{\raggedleft\arraybackslash}p{0.154\dimexpr\linewidth-10\tabcolsep\relax}>{\raggedleft\arraybackslash}p{0.154\dimexpr\linewidth-10\tabcolsep\relax}@{}}
\toprule
\textbf{Pair} & \textbf{Gas, any temp} & \textbf{EV at 77 °F, no hotel charging} & \textbf{EV at 77 °F, hotel charging} & \textbf{EV at 19 °F, hotel charging} \\
\midrule
Ioniq 5 vs Tucson & 3 & 4 & 4 & 5 \\
R2 vs Bronco Sport & 3 & 4 & 4 & 5 \\
R1T (Conserve) vs Tacoma & 3 & 4 & 4 & 4 \\
Model 3 vs 330i & 3 & 4 & 4 & 5 \\
Model Y vs RAV4 & 3 & 4 & 4 & 5 \\
Lightning vs F-150 & 3 & 5 & 5 & 5 \\
\bottomrule
\end{tabular}
\end{center}

At an 8-hour limit the gas vehicles need 4 nights and the EVs 5--7. Charging at the hotel saves the EVs 1.2--4.6 hours without a trailer, and up to a night, because each day starts at 100\% instead of with whatever charge the last stop left.

\subsection{Towing}

Towing widens the gap more than any other factor. The gas vehicles finish in 46--47 hours with either trailer, slowed mainly by the 65 mph cap. The electric pickups' energy use rises 54--76\% with the travel trailer, and their charging stops rise with it. The teardrop costs much less: the R2's gap grows by about an hour over driving without a trailer, the Ioniq 5's by 1.5 hours, the R1T's by 0.7 hours against All-Purpose (the mode it tows in), the Model Y's by 2.3 hours, and the Lightning's shrinks slightly, because the 65 mph cap slows the gas vehicle as well.

\begin{figure}[t]
\centering
\includegraphics[width=\linewidth]{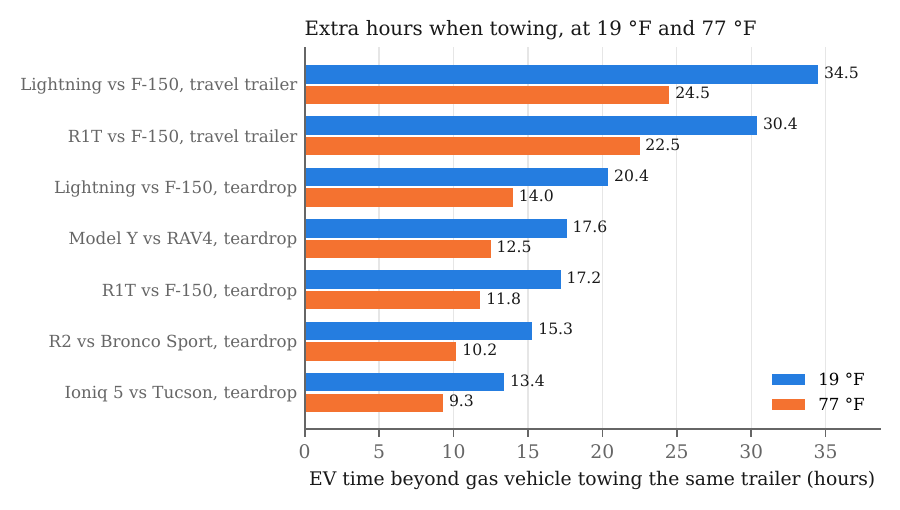}
\caption{Each EV against the gas vehicle towing the same trailer. The R1T and Lightning both tow against the gas F-150, not the Tacoma, because the 5,950 lb travel trailer would be about 92\% of the Tacoma's 6,500 lb rating, beyond the margin most owners tow with; a full-size truck is the usual choice at that weight. The R2, Model Y and Ioniq 5 tow only the teardrop, against the gas Bronco Sport, RAV4 and Tucson. Gas times barely move with temperature (46.1--46.9 h), so the gap grows almost entirely on the EV side.}
\label{fig:2}
\end{figure}

\begin{center}\small
\begin{tabular}{@{}>{\raggedright\arraybackslash}p{0.471\dimexpr\linewidth-10\tabcolsep\relax}>{\raggedleft\arraybackslash}p{0.132\dimexpr\linewidth-10\tabcolsep\relax}>{\raggedleft\arraybackslash}p{0.132\dimexpr\linewidth-10\tabcolsep\relax}>{\raggedleft\arraybackslash}p{0.132\dimexpr\linewidth-10\tabcolsep\relax}>{\raggedleft\arraybackslash}p{0.132\dimexpr\linewidth-10\tabcolsep\relax}@{}}
\toprule
\textbf{EV vs gas rival, trailer} & \textbf{19 °F} & \textbf{50 °F} & \textbf{77 °F} & \textbf{100 °F} \\
\midrule
Lightning vs gas F-150, travel trailer & +34.5 h & +26.9 h & +24.5 h & +26.2 h \\
R1T vs gas F-150, travel trailer & +30.4 h & +24.6 h & +22.5 h & +24.3 h \\
Lightning vs gas F-150, teardrop & +20.4 h & +15.6 h & +14.0 h & +15.1 h \\
Model Y vs gas RAV4, teardrop & +17.6 h & +13.9 h & +12.5 h & +13.9 h \\
R1T vs gas F-150, teardrop & +17.2 h & +13.0 h & +11.8 h & +12.8 h \\
R2 vs gas Bronco Sport, teardrop & +15.3 h & +11.8 h & +10.2 h & +11.6 h \\
Ioniq 5 vs gas Tucson, teardrop & +13.4 h & +10.2 h & +9.3 h & +10.1 h \\
\bottomrule
\end{tabular}
\end{center}

Values are the EV's extra time over the gas vehicle towing the same trailer. With the travel trailer at 19 °F, the Lightning takes 81.4 hours and 55 stops against the gas F-150's 46.9 hours and 11 stops. At 10 hours a day that is 8 nights against 4; hotel charging saves the Lightning 4.4 hours and one night. At 19 °F both electric pickups also drive about 120 miles farther than at 77 °F, detouring to reach chargers within range.

\subsection{Validation against a real trip}

To check the EV model against real driving, we replayed one owner's 65-day, roughly 10,000-mile road trip in a 2019 Tesla Model 3 Long Range AWD (June 5 -- August 8, 2025), through the Southwest, the Gulf Coast, Florida, the East Coast, Maine, Quebec and Ontario, the upper Midwest and the northern plains. The car's charging history gives the energy of each of its 115 Supercharger sessions, and receipts cover 5 sessions on other networks. Overnight charging at hotels, RV hookups and family homes filled in the rest.

\textbf{Method.} Each leg between charging stops was driven over the same OSRM routing and physics model as the study, at 5 mph over, the owner's usual cruising speed, with hourly temperature and wind for that day and place from the Open-Meteo historical archive. Sightseeing detours the owner reported, such as national parks and Skyline Drive, were added as stops. The battery was set to 88\% of its new usable capacity (64.7 kWh) to allow for six years of wear. Overnight charges to full split the trip into 10 stretches. Within each, the energy the model predicts should match the energy charged into the battery (session kWh × 0.95 for DC fast charging, × 0.88 for AC), apart from the unknown charge levels at the stretch's start and end.

\begin{center}\small
\begin{tabular}{@{}>{\raggedright\arraybackslash}p{0.525\dimexpr\linewidth-6\tabcolsep\relax}>{\raggedleft\arraybackslash}p{0.279\dimexpr\linewidth-6\tabcolsep\relax}>{\raggedleft\arraybackslash}p{0.197\dimexpr\linewidth-6\tabcolsep\relax}@{}}
\toprule
\textbf{Stretch} & \textbf{Miles} & \textbf{Model ÷ charged} \\
\midrule
Chico, CA → Alamogordo, NM & 1,360 & 1.05 \\
Carlsbad, NM → Austin, TX & 565 & 1.03 \\
D'Iberville, MS → Marathon, FL & 950 & 1.13 \\
Key West, FL → Yemassee, SC & 721 & 1.08 \\
Raleigh, NC → Springfield, VA & 778 & 1.00 \\
Casselman, ON → Thunder Bay, ON & 964 & 0.97 \\
Kabetogama, MN → Truckee, CA & 2,214 & 0.96 \\
Three short stretches, about 80 kWh each & – & 0.85–1.37 \\
\textbf{All 10 stretches} & \textbf{about 8,500} & \textbf{1.01} \\
\bottomrule
\end{tabular}
\end{center}

\textbf{Energy.} On model 1.16.1, which lowers air density with elevation (section B.2), the model predicted 2,430 kWh over all 10 stretches against 2,397 kWh charged into the battery, within 1.4\%. Six of the seven long stretches fall within 8\%, and five within 5\%; the exception, the flat, warm run from the Gulf Coast to the Florida Keys, comes out 13\% high. The short stretches scatter more because a stretch's unknown starting and ending charge is worth up to about ±19 kWh, a quarter of a short stretch's energy. An earlier replay on model 1.9.1 had driven at the speed limit rather than 5 mph over and reported 2,347 kWh (2.1\% under); at the speed limit, model 1.16.1 predicts 2,270 kWh (5.3\% under), about 80 kWh of the difference coming from thinner air on the mountain and high-desert stretches. One leg was routed in reverse: because of the same Carlin Tunnel closure (section 3.8), the routing data sends westbound traffic between Elko and Carlin, Nevada, on a 358-mile detour, so that leg, driven in 2025 before the closure, uses the eastbound route.

\textbf{Charging time.} The charging history records energy but not session length. So for 56 Supercharger stops followed by another the same day, we took the time between the two sessions' starts minus the drive between them. That dwell time includes parking, restroom and meal time, so it should be at or above the true charge time. In the first replay (at the speed limit, 54 stops), the planner's curve for this car at the time held 250 kW up to 50\% charge. It predicted a median of 8.3 minutes per stop, and 87\% of stops took longer, by a median of 11.0 minutes. A curve built from published V3 Supercharger tests of 2019-era cars (250 kW to about 23\%, about 120 kW at 50\%, 54 kW at 80\%) predicted a median of 14.6 minutes, leaving a plausible median of 3.5 minutes of other time per stop. In the rerun at 5 mph over, that curve predicts a median of 15.1 minutes; because the faster modeled drive between stops is shorter, the median other time grows to 11.4 minutes, and 77\% of stops take at least the predicted time. The inferred dwell therefore depends on the assumed driving speed, but neither run suggests the researched curve is too fast. The two timed non-Tesla sessions: a 17-minute session on a 50 kW charger matched the curve (16.3 minutes), and a 20.9-minute Electrify America session finished 7 minutes sooner than the Supercharger curve predicts (28.0 minutes), as expected for a car that charges faster on CCS than on Superchargers above about 25\%.

\textbf{What this means for the study.} The physics model's energy use held to within a few percent on real roads, in real weather, with a real car. The error that mattered was the charging curve: an optimistic, unmeasured curve understated charging time by almost half, the same error the study's earlier Tesla curves had. The study's Model 3 and Model Y now use measured curves (section 2.2), and the planner now has the researched curve for 2018--2020 Model 3 Long Range cars. The replay also exposed a routing-data glitch: a road stretch with a near-zero travel time gave an impossible speed and added 61 kWh to one of the replay's 143 legs. It touches 0.01\% of the study route's drag term, so the study results are unaffected, and the planner now caps stretch speeds at 90 mph.

\subsection{Energy and fuel costs}

At public charging prices, every EV costs more to fuel than its gas counterpart on this route. At 77 °F the EVs' energy costs \$403--791 against \$329--499 for gasoline, 21--59\% more. Averaged along the route, charging costs \$0.41 per kWh and regular gasoline \$3.58 per gallon, pulled up by California and Nevada.

\begin{center}\small
\begin{tabular}{@{}>{\raggedright\arraybackslash}p{0.283\dimexpr\linewidth-14\tabcolsep\relax}>{\raggedleft\arraybackslash}p{0.130\dimexpr\linewidth-14\tabcolsep\relax}>{\raggedleft\arraybackslash}p{0.098\dimexpr\linewidth-14\tabcolsep\relax}>{\raggedleft\arraybackslash}p{0.109\dimexpr\linewidth-14\tabcolsep\relax}>{\raggedleft\arraybackslash}p{0.109\dimexpr\linewidth-14\tabcolsep\relax}>{\raggedleft\arraybackslash}p{0.141\dimexpr\linewidth-14\tabcolsep\relax}>{\raggedleft\arraybackslash}p{0.130\dimexpr\linewidth-14\tabcolsep\relax}@{}}
\toprule
\textbf{Pair} & \textbf{EV energy bought} & \textbf{EV cost} & \textbf{Gas fuel} & \textbf{Gas cost} & \textbf{EV extra cost} & \textbf{Break-even charging price} \\
\midrule
Ioniq 5 vs Tucson & 1,270 kWh & \$519 & 105 gal & \$374 & +\$144 (39\%) & \$0.29/kWh \\
R1T (Conserve) vs Tacoma & 1,561 kWh & \$638 & 135 gal & \$483 & +\$155 (32\%) & \$0.31/kWh \\
R2 vs Bronco Sport & 1,259 kWh & \$514 & 119 gal & \$425 & +\$90 (21\%) & \$0.34/kWh \\
Model 3 vs 330i & 986 kWh & \$403 & 92 gal & \$329 & +\$74 (22\%) & \$0.33/kWh \\
Model Y vs RAV4 & 1,094 kWh & \$447 & 97 gal & \$347 & +\$100 (29\%) & \$0.32/kWh \\
Lightning vs F-150 & 1,939 kWh & \$791 & 140 gal & \$499 & +\$292 (59\%) & \$0.26/kWh \\
\bottomrule
\end{tabular}
\end{center}

Each EV would cost less than its gas counterpart below its break-even price, \$0.26--0.34 per kWh at 77 °F. AAA's average along the route is above every one of them, and fast charging typically costs more than Level 2. Charging at home before leaving, or at a hotel that offers it free, would bring the EVs' costs down. The order follows energy use per mile more than it does trip time: the Ioniq 5 has the smallest time gap but the second-largest cost gap in percentage terms (39\%), and its break-even price (\$0.29/kWh) is second lowest. Only the Lightning's is lower (\$0.26/kWh); the R1T in Conserve mode sits mid-pack at \$0.31/kWh.

Cold raises the EVs' costs 29--31\% at 19 °F, against 12--16\% for the gas vehicles, so the EVs' premium grows to 37--77\%.

\begin{center}\small
\begin{tabular}{@{}>{\raggedright\arraybackslash}p{0.310\dimexpr\linewidth-10\tabcolsep\relax}>{\raggedleft\arraybackslash}p{0.190\dimexpr\linewidth-10\tabcolsep\relax}>{\raggedleft\arraybackslash}p{0.167\dimexpr\linewidth-10\tabcolsep\relax}>{\raggedleft\arraybackslash}p{0.167\dimexpr\linewidth-10\tabcolsep\relax}>{\raggedleft\arraybackslash}p{0.167\dimexpr\linewidth-10\tabcolsep\relax}@{}}
\toprule
\textbf{Pair, EV vs gas cost} & \textbf{19 °F} & \textbf{50 °F} & \textbf{77 °F} & \textbf{100 °F} \\
\midrule
Ioniq 5 vs Tucson & \$670 vs \$427 & \$551 vs \$384 & \$519 vs \$374 & \$528 vs \$379 \\
R1T (Conserve) vs Tacoma & \$823 vs \$557 & \$675 vs \$498 & \$638 vs \$483 & \$646 vs \$484 \\
R2 vs Bronco Sport & \$667 vs \$488 & \$547 vs \$438 & \$514 vs \$425 & \$524 vs \$427 \\
Model 3 vs 330i & \$529 vs \$369 & \$428 vs \$335 & \$403 vs \$329 & \$417 vs \$337 \\
Model Y vs RAV4 & \$584 vs \$397 & \$476 vs \$357 & \$447 vs \$347 & \$459 vs \$352 \\
Lightning vs F-150 & \$1,027 vs \$580 & \$842 vs \$516 & \$791 vs \$499 & \$791 vs \$497 \\
\bottomrule
\end{tabular}
\end{center}

Towing widens the cost gap as it widens the time gap. At 77 °F:

\begin{center}\small
\begin{tabular}{@{}>{\raggedright\arraybackslash}p{0.500\dimexpr\linewidth-8\tabcolsep\relax}>{\raggedleft\arraybackslash}p{0.141\dimexpr\linewidth-8\tabcolsep\relax}>{\raggedleft\arraybackslash}p{0.156\dimexpr\linewidth-8\tabcolsep\relax}>{\raggedleft\arraybackslash}p{0.203\dimexpr\linewidth-8\tabcolsep\relax}@{}}
\toprule
\textbf{EV vs gas rival, trailer} & \textbf{EV cost} & \textbf{Gas cost} & \textbf{EV extra cost} \\
\midrule
Lightning vs gas F-150, travel trailer & \$1,209 & \$760 & +\$449 (59\%) \\
R1T vs gas F-150, travel trailer & \$1,309 & \$760 & +\$548 (72\%) \\
Lightning vs gas F-150, teardrop & \$770 & \$494 & +\$276 (56\%) \\
R1T vs gas F-150, teardrop & \$805 & \$494 & +\$311 (63\%) \\
Model Y vs gas RAV4, teardrop & \$541 & \$391 & +\$150 (38\%) \\
R2 vs gas Bronco Sport, teardrop & \$573 & \$455 & +\$118 (26\%) \\
Ioniq 5 vs gas Tucson, teardrop & \$595 & \$423 & +\$173 (41\%) \\
\bottomrule
\end{tabular}
\end{center}

The R1T reaches New York 2.0 hours sooner than the Lightning with the travel trailer but uses more energy, since it tows in All-Purpose mode, so it costs more. Costs leave out tolls, parking and lodging. Every run's costs are in Appendix A.3.

\subsection{Seasons}

The fixed temperatures above apply one temperature to the whole route and leave out wind. To see how the gap moves through the year, 88 more runs drove eleven EVs in January, April, July and October, in both directions, at 5 mph over without a trailer. The eleven are the six study EVs and five more, each against a gas vehicle: the Kia EV6 Long Range RWD, Chevrolet Equinox EV FWD, Ford Mustang Mach-E AWD Extended Range and Volkswagen ID.4 AWD against the RAV4, and the Tesla Cybertruck Dual Motor against the gas F-150. Each 2 km chunk gets the month's typical daytime temperature for its location and elevation, from the ERA5 and NOAA climatology the planner uses, and the month's typical wind from the NARR climatology as a headwind component. The EVs are planned with that month's climate and wind; the gas vehicles drive with the same temperatures and headwinds, chunk by chunk. Costs were not computed for these runs.

\begin{center}\small
\begin{tabular}{@{}lrrrrr@{}}
\toprule
\textbf{Month} & \textbf{Mean temp} & \multicolumn{2}{c}{\textbf{Eastbound gap}} & \multicolumn{2}{c}{\textbf{Westbound gap}} \\
 & & \textbf{average} & \textbf{range} & \textbf{average} & \textbf{range} \\
\midrule
January & 31 °F & +13.5 h & 10.0--18.7 h & +14.7 h & 10.8--19.8 h \\
April & 54 °F & +11.4 h & 8.2--15.8 h & +12.7 h & 9.4--17.6 h \\
July & 82 °F & +10.5 h & 7.4--14.6 h & +11.4 h & 8.2--16.0 h \\
October & 58 °F & +11.0 h & 7.9--15.3 h & +12.3 h & 9.2--17.2 h \\
\bottomrule
\end{tabular}
\end{center}

Gaps are each EV's extra time over its gas counterpart, across the eleven pairs; mean temperature is the route's average daytime temperature for the month. July is the fastest month and January the slowest for every EV in both directions; January adds 2.4--4.7 hours over July. The order barely moves: the EV6 is fastest in seven of the eight month and direction runs (the Ioniq 5 beat it by about 2 minutes in January eastbound), the R1T is third and the Lightning last in all eight. For the six study pairs, the eastbound gap averages 12.6 hours in January, between the fixed-temperature averages at 19 and 50 °F (14.6 and 11.2 hours), and 9.9 hours in July, close to the 10.0 at 77 °F. Westbound trips take the EVs 2.2--3.5 hours longer than eastbound. About half of that is a detour, not the direction. The westbound Carlin Tunnel on I-80 in northern Nevada has been closed since a multi-vehicle crash and fire on December 11, 2026; westbound traffic now uses a bypass through Carlin Canyon, but the study's routing data predates the map edits that added it. So the westbound route avoids I-80 in northern Nevada and crosses the state on US-50 through Ely instead. That makes it 42 miles longer, and the gas vehicles spend 1.5 hours more driving it (40.8--41.5 hours in all, against 39.3--39.8). With the bypass in the routing data, both directions would follow I-80 through Elko and Wells. Wind matters less: in separate April runs of the Model Y and R1T on this route, typical wind saved 18--20 minutes eastbound and cost 16--20 minutes westbound against still air, so the direction itself adds only about 20 minutes each way.

\section{Discussion}

\subsection{What sets the gap}

The gap is almost entirely charging time: at 77 °F with no trailer, each EV's total charging time is within 0.5 hours of its extra hours. Charging time depends on how much energy the trip needs and how fast the battery takes it.

\begin{itemize}
\tightlist
\item
  \textbf{Energy per mile} separates the pickups from the rest. The Lightning uses 573 Wh/mi at 77 °F, 1.5--2 times the cars and SUVs, and has the largest gap (14.9 hours). The R1T in Conserve mode uses 456 Wh/mi, yet its gap (8.7 hours) is second only to the Ioniq 5's: its 140 kWh pack and fast charging need only 22 stops, the fewest of any EV.
\item
  \textbf{Charging speed} sets the order among the cars and SUVs (section 4.2). The Ioniq 5 uses the most energy of the four (380 Wh/mi) but has the smallest gap, 7.8 hours; the Model 3 uses the least (291 Wh/mi) and ties the R2 for second.
\item
  \textbf{Gas vehicles barely vary.} Their times span 39.3--40.0 hours whatever the vehicle or temperature, because a 10-minute fuel stop every 300--400 miles is a small share of the trip.
\end{itemize}

\subsection{Charging curves matter as much as efficiency}

Energy use per mile sets how much charging a trip needs; the charging curve sets how long that charging takes. Three comparisons show the difference (77 °F, 5 mph over, no trailer):

\begin{itemize}
\tightlist
\item
  \textbf{Ioniq 5 and Model 3:} the Ioniq 5 uses 31\% more energy per mile (380 against 291 Wh/mi), yet spends less time charging (7.8 hours against 9.1) and arrives 1.2 hours sooner. Its curve climbs to 263 kW at 51\% and takes 16.8 minutes for 10--80\%; the Model 3's falls to 96 kW by 50\% and takes 32.3.
\item
  \textbf{Ioniq 5 and R2:} 380 and 373 Wh/mi. The Ioniq 5 charges for 7.8 hours against the R2's 9.4, because the R2's curve falls to about 145 kW by 50\% while the Ioniq 5's is still climbing.
\item
  \textbf{R1T and Lightning:} in All-Purpose mode the R1T uses 551 Wh/mi, 4\% less than the Lightning's 573, yet charges for 10.9 hours against 14.4, so its gap is 11.1 hours against 14.9. Conserve mode cuts the R1T's gap further, to 8.7 hours.
\end{itemize}

Comparisons that rank EVs by efficiency or peak charging power alone can misstate trip times by several hours. What counts is the whole curve, across the range of charge where a road-tripper actually arrives and leaves.

\subsection{Temperature}

Cold costs EVs through cabin heating, denser air and lower drivetrain efficiency, which together raise energy use 32--36\% at 19 °F. A gas engine heats the cabin with waste heat, so its fuel use rises far less. Heat costs EVs less than cold: air conditioning at 100 °F adds 0.8--1.2 hours over 77 °F.

\subsection{Daily limits close most of the gap}

A daily limit turns hours into nights, and nights are what most travellers plan around. At 10 hours a day and 77 °F, every EV but the Lightning needs just one night more than its counterpart, with or without hotel charging; the Lightning needs two. Charging overnight helps most where it replaces a long midday stop: it saved the Lightning up to 4.6 hours and the R1T in All-Purpose mode up to 3.7 hours of road time without a trailer. With a travel trailer it saves 3.2--4.7 hours and a night in five of the eight runs, but the truck still stops to charge every 51--69 miles.

\subsection{Towing}

A travel trailer's drag raises EV energy use 54--76\%, and a gas truck absorbs the same load with a large tank and quick stops. The 65 mph towing cap partly offsets the trailer for both vehicles: with the teardrop, the Lightning used less energy per mile (561 Wh/mi) than without a trailer at 5 mph over (573 Wh/mi). Towing a large trailer remains the case where current electric pickups trail gas trucks most: about 1.7 times the gas truck's time at 19 °F. A small trailer behind a car or SUV adds little to the gap.

\section{Limitations}

These are simulated trips, so the results compare vehicles under identical, idealized conditions rather than predict a real drive.

\begin{itemize}
\tightlist
\item
  \textbf{Not modelled in the study runs:} traffic, wind (only the seasonal runs in section 3.8 and the real-trip validation in section 3.6 include it), rain and snow, charger queues and broken chargers, meal and rest breaks that would overlap charging, and cold-start losses on short legs.
\item
  \textbf{Charger availability} is taken as every listed DC fast charger working at its rated power, from one snapshot of the station data. Which Superchargers are open to other EVs changes month to month; each one Tesla opens shortens the non-Tesla plans that detour or stop more often to avoid it. Queues or derated stalls would widen the gap; overlapping charging with meals would narrow it.
\item
  \textbf{Gas vehicle physics} uses published mpg, tank size and weight, but estimated drag (no published figure exists for several, including the Bronco Sport). The fuel model is fitted to EPA highway mpg, so drag mainly affects how mpg shifts with speed, temperature and towing.
\item
  \textbf{Charging curves} for the R1T and F-150 Lightning are fitted to a few measured points and 10--80\% times, not measured point by point. Above 80\%, the R2's and Lightning's are estimated. The other curves are measured on Tesla Superchargers or European CCS chargers; real sessions vary with charger, battery temperature and software.
\item
  \textbf{Hotel charging} assumes a charger at every overnight stop and no charging en route to it.
\item
  \textbf{One route} was studied. Routes through areas with sparse fast chargers, or mostly two-lane roads, could change the gaps.
\item
  \textbf{Routing data} is a mid-December 2026 OpenStreetMap snapshot. It has the westbound Carlin Tunnel closure on I-80 but not the bypass, so the westbound seasonal runs detour on US-50 (section 3.8). The eastbound study route is unaffected.
\item
  \textbf{One run per condition:} the planner and gas model are deterministic, so there is no sampling error, but small changes in charger choice can shift a result by tens of minutes.
\item
  \textbf{Validation} (section 3.6) covers one car and one trip. Charging time is inferred from the gaps between sessions, since session lengths weren't recorded, and the charge level at each stretch's start and end is unknown.
\item
  \textbf{Costs} use one day's prices (AAA, December 13, 2026) and AAA's average across all public chargers, which mixes Level 2 with typically pricier DC fast charging. Energy is priced where it is used, not at the stations a driver would choose, and network memberships, time-of-day pricing, free hotel charging and tolls are not modelled.
\end{itemize}

\section{Conclusion}

Crossing the US in a current EV takes 8--15 hours longer than in a matched gas vehicle when driven straight through, and one extra night on a 10-hour-a-day schedule (two for the full-size pickup). The size of the gap is set by energy use per mile and the shape of the charging curve: a fast-charging compact SUV adds about 8 hours; the other cars and SUVs, and a mid-size electric pickup in its efficiency mode, 9--10; and a full-size electric pickup about 15. Cold adds about 4.5 hours to the average gap, heat about 1. In each season's typical weather the EVs are fastest in July and slowest in January, and their order hardly changes. Towing a large trailer is where the gap is widest, at 23--35 hours. For trip planning, accurate charging curves matter as much as efficiency. At public charging prices the EVs also cost 21--59\% more to fuel, breaking even with gasoline at \$0.26--0.34 per kWh.

\section*{Data, code and sources}
\addcontentsline{toc}{section}{Data, code and sources}

\begin{itemize}
\tightlist
\item
  \textbf{Results:} every run's values are in Appendix A.
\item
  \textbf{Model:} the equations, parameters and algorithms behind the gasoline model and the day splits are in Appendix B.
\item
  \textbf{EV planner and vehicle profiles:} \href{https://evroadtripplanner.com}{evroadtripplanner.com}, from EPA (\href{https://www.fueleconomy.gov}{fueleconomy.gov}) labels, OpenEV Data and Open EV Data (Kilowatt), with researched battery, drag and charging figures.
\item
  \textbf{Fuel stations:} \href{https://www.openstreetmap.org}{OpenStreetMap} contributors, \texttt{amenity=fuel}, North America extract.
\item
  \textbf{Measured charging curves:} \href{https://www.fastnedcharging.com/en/brands-overview/tesla?model=Model\%20Y}{Fastned: Tesla Model Y}; \href{https://www.fastnedcharging.com/en/brands-overview/hyundai?model=IONIQ\%205}{Fastned: Hyundai IONIQ 5}; \href{https://evkx.net/models/tesla/model_3/model_3_long_range_my2024/chargingcurve/}{EVKX: Model 3 Long Range MY2024}; \href{https://evkx.net/models/tesla/model_y/model_y_long_range/chargingcurve/}{EVKX: Model Y Long Range}; \href{https://evkx.net/models/hyundai/ioniq_5/ioniq_5_long_range_awd/chargingcurve/}{EVKX: Ioniq 5 Long Range AWD}; \href{https://www.electrive.com/2024/04/18/tesla-model-3-highland-noticeably-better-but-not-perfect/}{electrive: Tesla Model 3 Highland test}; \href{https://www.electrive.com/2025/03/27/juniper-review-how-tesla-has-tuned-the-model-y-for-comfort/}{electrive: Model Y Juniper review}.
\item
  \textbf{F-150 Lightning charging:} \href{https://evchargingstations.com/chargingnews/ford-f-150-lightning-dc-fast-charging-analysis-10-80/}{EVChargingStations.com: F-150 Lightning DC fast-charging analysis (10--80\%)}; \href{https://insideevs.com/news/615115/ford-f150-lightning-charging-analysis/}{InsideEVs: F-150 Lightning charging analysis}; \href{https://www.f150lightningforum.com/2026/07/29/20000-mile-charging-tests/}{F150LightningForum: 20,000 mile charging tests}.
\item
  \textbf{Rivian charging:} \href{https://rivian.com/stories/software-update-2025-18}{Rivian: Software Update 2025.18}; \href{https://riviantrackr.com/news/rivians-latest-software-update-boosts-fast-charging-speeds/}{RivianTrackr: Rivian's latest software update boosts fast charging speeds}; \href{https://insideevs.com/news/800786/rivian-r2-charging-speed-tested/}{InsideEVs: Rivian R2 charging speed tested}.
\item
  \textbf{Rivian R2 specifications:} \href{https://evkx.net/models/rivian/r2/r2_dual-motor_awd_performance/specifications/}{evkx.net: R2 Dual-Motor AWD Performance} (drag coefficient); \href{https://riviantrackr.com/news/r2-gets-a-heat-pump-across-the-entire-lineup/}{RivianTrackr: R2 gets a heat pump across the entire lineup}.
\item
  \textbf{Rivian Conserve mode:} \href{https://rivian.com/stories/meet-the-new-r1}{Rivian: Meet the new R1}; \href{https://www.thedrive.com/news/how-rivian-fixed-conserve-mode-so-the-r1t-and-r1s-will-stop-eating-tires}{The Drive: How Rivian fixed Conserve mode so the R1T and R1S will stop eating tires}.
\item
  \textbf{Bronco Sport:} \href{https://www.fromtheroad.ford.com/content/dam/fordmediasite/us/en/library/2025/specs/2025-Bronco-Sport-Technical-Specs.pdf}{Ford: 2025 Bronco Sport technical specifications}; \href{https://www.edmunds.com/ford/bronco-sport/2025/st-402048675/features-specs}{Edmunds: 2025 Bronco Sport Badlands specs}; \href{https://www.kbb.com/ford/bronco-sport/2025/badlands}{KBB: 2025 Bronco Sport Badlands}.
\item
  \textbf{Seasonal weather (section 3.8):} the planner's monthly climatology: typical daytime temperatures from ERA5 and NOAA CPC data, and typical winds from NARR.
\item
  \textbf{Validation (section 3.6):} hourly weather from the \href{https://open-meteo.com/en/docs/historical-weather-api}{Open-Meteo historical weather API}. The 2019 Model 3 curve draws on \href{https://insideevs.com/news/427836/tesla-model-3-v3-supercharging-test/}{InsideEVs' V3 Supercharging test}, \href{https://cleantechnica.com/2019/06/24/tesla-model-3-on-supercharger-v3-adds-50-range-in-under-12-minutes-charts/}{CleanTechnica's V3 charts} and \href{https://evkx.net/models/tesla/model_3/model_3_long_range_gen1/charging/}{EVKX's Gen 1 Long Range curve}; CCS behaviour from \href{https://insideevs.com/news/507489/tesla-model3-charging-faster-ccs2/}{InsideEVs}. The owner's charging records are private and not published.
\item
  \textbf{Prices (section 2.7):} AAA's \href{https://gasprices.aaa.com/ev-charging-prices/}{EV charging prices by state}, \href{https://gasprices.aaa.com/state-gas-price-averages/}{state gas price averages} and the metro averages on its state pages (for example \href{https://gasprices.aaa.com/?state=CA}{California}), all as of December 13, 2026. Each route segment's state and county come from reverse geocoding OpenStreetMap data with Photon.
\end{itemize}

\section*{References}
\addcontentsline{toc}{section}{References}

\begin{enumerate}
\def\labelenumi{\arabic{enumi}.}
\tightlist
\item
  J. D. Starner, ``Comparing Relative Convenience of Non-Commute Trips in Battery Electric Vehicles Versus Internal Combustion Engine Vehicles in the Contiguous United States,'' M.S. thesis, Virginia Tech, 2021. \href{http://hdl.handle.net/10919/112664}{hdl.handle.net/10919/112664}
\item
  V. Pencheva, A. Asenov and M. Kulev, ``Study on Long-Distance Electric Mobility on a Multinational Route,'' \emph{World Electric Vehicle Journal}, vol.~16, no. 4, 204, 2025. \href{https://doi.org/10.3390/wevj16040204}{doi:10.3390/wevj16040204}
\item
  E. Wood, C. Rames, M. Muratori, S. Raghavan and M. Melaina, ``National Plug-In Electric Vehicle Infrastructure Analysis,'' NREL/TP-5400-69031, National Renewable Energy Laboratory, 2017. \href{https://doi.org/10.2172/1393792}{doi:10.2172/1393792}
\item
  M. Baum, J. Dibbelt, A. Gemsa, D. Wagner and T. Zündorf, ``Shortest Feasible Paths with Charging Stops for Battery Electric Vehicles,'' \emph{Transportation Science}, vol.~53, no. 6, pp.~1627--1655, 2019. \href{https://doi.org/10.1287/trsc.2018.0889}{doi:10.1287/trsc.2018.0889}
\item
  A. Montoya, C. Guéret, J. E. Mendoza and J. G. Villegas, ``The electric vehicle routing problem with nonlinear charging function,'' \emph{Transportation Research Part B}, vol.~103, pp.~87--110, 2017. \href{https://doi.org/10.1016/j.trb.2017.02.004}{doi:10.1016/j.trb.2017.02.004}
\item
  Y. He, K. M. Kockelman and K. A. Perrine, ``Optimal locations of U.S. fast charging stations for long-distance trip completion by battery electric vehicles,'' \emph{Journal of Cleaner Production}, vol.~214, pp.~452--461, 2019. \href{https://doi.org/10.1016/j.jclepro.2018.12.188}{doi:10.1016/j.jclepro.2018.12.188}
\item
  A. Popiolek, Z. Dimitrova, J. Hassler, M. Petit and P. Dessante, ``Comparison of decentralised fast-charging strategies for long-distance trips with electric vehicles,'' \emph{Transportation Research Part D}, vol.~124, 103953, 2023. \href{https://doi.org/10.1016/j.trd.2023.103953}{doi:10.1016/j.trd.2023.103953}
\item
  C. Fiori, K. Ahn and H. A. Rakha, ``Power-based electric vehicle energy consumption model: Model development and validation,'' \emph{Applied Energy}, vol.~168, pp.~257--268, 2016. \href{https://doi.org/10.1016/j.apenergy.2016.01.097}{doi:10.1016/j.apenergy.2016.01.097}
\item
  T. Yuksel and J. J. Michalek, ``Effects of Regional Temperature on Electric Vehicle Efficiency, Range, and Emissions in the United States,'' \emph{Environmental Science \& Technology}, vol.~49, no. 6, pp.~3974--3980, 2015. \href{https://doi.org/10.1021/es505621s}{doi:10.1021/es505621s}
\item
  AAA, ``AAA Electric Vehicle Range Testing,'' research report, February 2019. \href{https://newsroom.aaa.com/wp-content/uploads/2019/06/AAA-Electric-Vehicle-Range-Testing-Report.pdf}{newsroom.aaa.com}
\item
  K. Humphries and A. Loiselle-Lapointe, ``Analysis of Heating System Impacts on Battery Electric Vehicle Operation at Cold Temperatures,'' \emph{World Electric Vehicle Journal}, vol.~17, no. 4, 168, 2026. \href{https://doi.org/10.3390/wevj17040168}{doi:10.3390/wevj17040168}
\item
  D. Clar-Garcia, M. Fabra-Rodriguez, H. Campello-Vicente and E. Velasco-Sanchez, ``Optimal DC Fast-Charging Strategies for Battery Electric Vehicles During Long-Distance Trips,'' \emph{Batteries}, vol.~11, no. 11, 394, 2025. \href{https://doi.org/10.3390/batteries11110394}{doi:10.3390/batteries11110394}
\item
  I. Timermans Ladero, ``Quantifying the Impact of Towing on BEV Energy Use: Instrumented On-Road Testing and Chassis Dynamometer Reproduction,'' SAE Technical Paper 2026-01-0431, 2026. \href{https://doi.org/10.4271/2026-01-0431}{doi:10.4271/2026-01-0431}
\item
  E. Robartes and N. J. Goodall, ``Evaluating the Virginia Department of Transportation's Potential Use of Electric Pickup Trucks Using Field Test Data,'' VTRC 26-R24, Virginia Transportation Research Council, 2025. \href{https://vtrc.virginia.gov/reports/all-reports/26-r24/}{vtrc.virginia.gov}
\item
  J. Thomas, H.-L. Hwang, B. West and S. Huff, ``Predicting Light-Duty Vehicle Fuel Economy as a Function of Highway Speed,'' \emph{SAE Int. J. Passenger Cars -- Mech. Syst.}, vol.~6, no. 2, pp.~859--875, 2013. \href{https://doi.org/10.4271/2013-01-1113}{doi:10.4271/2013-01-1113}
\item
  H. A. Rakha, K. Ahn, K. Moran, B. Saerens and E. Van den Bulck, ``Virginia Tech Comprehensive Power-Based Fuel Consumption Model: Model development and testing,'' \emph{Transportation Research Part D}, vol.~16, no. 7, pp.~492--503, 2011. \href{https://doi.org/10.1016/j.trd.2011.05.008}{doi:10.1016/j.trd.2011.05.008}
\item
  D. Harvey and D. Nelson, ``Willans Line Bidirectional Power Flow Model for Energy Consumption of Electric Vehicles,'' \emph{SAE Int. J. Adv. \& Curr. Prac. in Mobility}, vol.~5, no. 1, pp.~33--50, 2022. \href{https://doi.org/10.4271/2022-01-0531}{doi:10.4271/2022-01-0531}
\item
  D. Rempel, C. Cullen, M. Matteson Bryan and G. Vianna Cezar, ``Reliability of Open Public Electric Vehicle Direct Current Fast Chargers,'' \emph{Human Factors}, vol.~66, pp.~2528--2538, 2024 (online 2023). \href{https://doi.org/10.1177/00187208231215242}{doi:10.1177/00187208231215242}
\item
  J.D. Power, ``2024 U.S. Electric Vehicle Experience (EVX) Public Charging Study,'' August 2024. \href{https://www.jdpower.com/business/press-releases/2024-us-electric-vehicle-experience-evx-public-charging-study}{jdpower.com}
\item
  T. Ketchum, ``Rivian Range Calculator for R1S, R1T \& R2,'' travisketchum.com, accessed December 2026. \href{https://travisketchum.com/range-calculator}{travisketchum.com/range-calculator}
\end{enumerate}

\appendix

\section{Full results}

All 56 runs, plus the R1T's six no-trailer runs repeated in All-Purpose mode, San Francisco to New York. R1T runs without a trailer are in Conserve mode unless marked. Times are hours driving straight through; gas stops take 10 minutes unless noted. Towing runs are capped at 65 mph.

\subsection{Time, stops and energy}

\subsubsection*{No trailer}
\addcontentsline{toc}{subsubsection}{No trailer}

\begingroup\footnotesize
\setlength{\tabcolsep}{3pt}
\begin{longtable}{@{}>{\raggedright\arraybackslash}p{0.272\dimexpr\linewidth-24\tabcolsep\relax}>{\raggedleft\arraybackslash}p{0.048\dimexpr\linewidth-24\tabcolsep\relax}>{\raggedleft\arraybackslash}p{0.068\dimexpr\linewidth-24\tabcolsep\relax}>{\raggedleft\arraybackslash}p{0.048\dimexpr\linewidth-24\tabcolsep\relax}>{\raggedleft\arraybackslash}p{0.048\dimexpr\linewidth-24\tabcolsep\relax}>{\raggedleft\arraybackslash}p{0.082\dimexpr\linewidth-24\tabcolsep\relax}>{\raggedleft\arraybackslash}p{0.082\dimexpr\linewidth-24\tabcolsep\relax}>{\raggedleft\arraybackslash}p{0.068\dimexpr\linewidth-24\tabcolsep\relax}>{\raggedleft\arraybackslash}p{0.082\dimexpr\linewidth-24\tabcolsep\relax}>{\raggedleft\arraybackslash}p{0.075\dimexpr\linewidth-24\tabcolsep\relax}>{\raggedleft\arraybackslash}p{0.068\dimexpr\linewidth-24\tabcolsep\relax}>{\raggedleft\arraybackslash}p{0.061\dimexpr\linewidth-24\tabcolsep\relax}@{}}
\toprule
\textbf{EV / gas rival} & \textbf{°F} & \textbf{mph over} & \textbf{EV h} & \textbf{Gas h} & \textbf{Gas h (15-min stops)} & \textbf{EV extra h} & \textbf{EV stops} & \textbf{EV charging h} & \textbf{Gas stops} & \textbf{EV Wh/mi} & \textbf{Gas mpg} \\
\midrule
\endhead
\bottomrule
\endfoot
Model 3 / 330i & 77 & 0 & 50.6 & 42.1 & 42.6 & 8.5 & 27 & 8.4 & 6 & 270 & 32.6 \\
Model 3 / 330i & 19 & 5 & 52.9 & 39.5 & 40.1 & 13.4 & 36 & 13.0 & 7 & 395 & 28.3 \\
Model 3 / 330i & 50 & 5 & 49.8 & 39.5 & 40.1 & 10.3 & 29 & 10.3 & 7 & 321 & 31.2 \\
Model 3 / 330i & 77 & 5 & 48.7 & 39.5 & 40.1 & 9.2 & 28 & 9.1 & 7 & 291 & 31.7 \\
Model 3 / 330i & 100 & 5 & 49.9 & 39.5 & 40.1 & 10.4 & 29 & 10.3 & 7 & 318 & 31.0 \\
Model 3 / 330i & 77 & 10 & 47.3 & 37.2 & 37.8 & 10.1 & 29 & 10.0 & 7 & 316 & 30.7 \\
Model Y / RAV4 & 19 & 5 & 54.5 & 39.9 & 40.6 & 14.6 & 36 & 14.5 & 9 & 435 & 26.2 \\
Model Y / RAV4 & 50 & 5 & 51.1 & 39.7 & 40.4 & 11.4 & 30 & 11.5 & 8 & 356 & 29.2 \\
Model Y / RAV4 & 77 & 5 & 49.9 & 39.7 & 40.4 & 10.2 & 29 & 10.4 & 8 & 326 & 30.0 \\
Model Y / RAV4 & 100 & 5 & 51.1 & 39.7 & 40.4 & 11.4 & 29 & 11.5 & 8 & 347 & 29.6 \\
Ioniq 5 / Tucson & 19 & 5 & 51.6 & 40.0 & 40.8 & 11.6 & 37 & 11.4 & 10 & 500 & 24.4 \\
Ioniq 5 / Tucson & 50 & 5 & 48.6 & 39.8 & 40.6 & 8.8 & 31 & 8.8 & 9 & 415 & 27.1 \\
Ioniq 5 / Tucson & 77 & 5 & 47.5 & 39.7 & 40.3 & 7.8 & 28 & 7.8 & 8 & 380 & 27.8 \\
Ioniq 5 / Tucson & 100 & 5 & 48.3 & 39.7 & 40.3 & 8.6 & 30 & 8.6 & 8 & 404 & 27.5 \\
R2 / Bronco Sport & 19 & 5 & 53.7 & 40.0 & 40.8 & 13.7 & 35 & 13.8 & 10 & 495 & 21.3 \\
R2 / Bronco Sport & 50 & 5 & 50.2 & 39.8 & 40.6 & 10.4 & 29 & 10.4 & 9 & 408 & 23.8 \\
R2 / Bronco Sport & 77 & 5 & 49.0 & 39.8 & 40.6 & 9.2 & 29 & 9.4 & 9 & 373 & 24.5 \\
R2 / Bronco Sport & 100 & 5 & 50.0 & 39.8 & 40.6 & 10.2 & 28 & 10.3 & 9 & 394 & 24.3 \\
R1T (Conserve) / Tacoma & 77 & 0 & 50.0 & 42.2 & 42.8 & 7.8 & 21 & 8.1 & 7 & 419 & 23.1 \\
R1T (Conserve) / Tacoma & 19 & 5 & 52.2 & 39.8 & 40.6 & 12.4 & 29 & 12.5 & 9 & 607 & 18.7 \\
R1T (Conserve) / Tacoma & 50 & 5 & 49.2 & 39.5 & 40.1 & 9.7 & 23 & 9.8 & 7 & 498 & 20.9 \\
R1T (Conserve) / Tacoma & 77 & 5 & 48.2 & 39.5 & 40.1 & 8.7 & 22 & 8.9 & 7 & 456 & 21.5 \\
R1T (Conserve) / Tacoma & 100 & 5 & 49.1 & 39.5 & 40.1 & 9.6 & 24 & 9.6 & 7 & 485 & 21.5 \\
R1T (Conserve) / Tacoma & 77 & 10 & 46.7 & 37.3 & 38.0 & 9.4 & 24 & 9.7 & 8 & 493 & 20.0 \\
R1T (All-Purpose) / Tacoma & 77 & 0 & 52.1 & 42.2 & 42.8 & 9.9 & 24 & 9.9 & 7 & 508 & 23.1 \\
R1T (All-Purpose) / Tacoma & 19 & 5 & 56.1 & 39.8 & 40.6 & 16.3 & 34 & 16.2 & 9 & 724 & 18.7 \\
R1T (All-Purpose) / Tacoma & 50 & 5 & 51.8 & 39.5 & 40.1 & 12.3 & 29 & 12.1 & 7 & 605 & 20.9 \\
R1T (All-Purpose) / Tacoma & 77 & 5 & 50.6 & 39.5 & 40.1 & 11.1 & 28 & 10.9 & 7 & 551 & 21.5 \\
R1T (All-Purpose) / Tacoma & 100 & 5 & 51.6 & 39.5 & 40.1 & 12.1 & 29 & 11.8 & 7 & 581 & 21.5 \\
R1T (All-Purpose) / Tacoma & 77 & 10 & 49.5 & 37.3 & 38.0 & 12.2 & 29 & 12.0 & 8 & 601 & 20.0 \\
Lightning / F-150 & 19 & 5 & 61.2 & 39.5 & 40.1 & 21.7 & 36 & 20.9 & 7 & 759 & 17.9 \\
Lightning / F-150 & 50 & 5 & 56.0 & 39.3 & 39.8 & 16.7 & 29 & 16.0 & 6 & 626 & 20.1 \\
Lightning / F-150 & 77 & 5 & 54.2 & 39.3 & 39.8 & 14.9 & 28 & 14.4 & 6 & 573 & 20.9 \\
Lightning / F-150 & 100 & 5 & 55.2 & 39.3 & 39.8 & 15.9 & 28 & 15.5 & 6 & 597 & 20.9 \\
\end{longtable}
\endgroup

\subsubsection*{Teardrop}
\addcontentsline{toc}{subsubsection}{Teardrop}

\begingroup\footnotesize
\setlength{\tabcolsep}{3pt}
\begin{longtable}{@{}>{\raggedright\arraybackslash}p{0.201\dimexpr\linewidth-24\tabcolsep\relax}>{\raggedleft\arraybackslash}p{0.052\dimexpr\linewidth-24\tabcolsep\relax}>{\raggedleft\arraybackslash}p{0.075\dimexpr\linewidth-24\tabcolsep\relax}>{\raggedleft\arraybackslash}p{0.052\dimexpr\linewidth-24\tabcolsep\relax}>{\raggedleft\arraybackslash}p{0.052\dimexpr\linewidth-24\tabcolsep\relax}>{\raggedleft\arraybackslash}p{0.090\dimexpr\linewidth-24\tabcolsep\relax}>{\raggedleft\arraybackslash}p{0.090\dimexpr\linewidth-24\tabcolsep\relax}>{\raggedleft\arraybackslash}p{0.075\dimexpr\linewidth-24\tabcolsep\relax}>{\raggedleft\arraybackslash}p{0.090\dimexpr\linewidth-24\tabcolsep\relax}>{\raggedleft\arraybackslash}p{0.082\dimexpr\linewidth-24\tabcolsep\relax}>{\raggedleft\arraybackslash}p{0.075\dimexpr\linewidth-24\tabcolsep\relax}>{\raggedleft\arraybackslash}p{0.067\dimexpr\linewidth-24\tabcolsep\relax}@{}}
\toprule
\textbf{EV / gas rival} & \textbf{°F} & \textbf{mph over} & \textbf{EV h} & \textbf{Gas h} & \textbf{Gas h (15-min stops)} & \textbf{EV extra h} & \textbf{EV stops} & \textbf{EV charging h} & \textbf{Gas stops} & \textbf{EV Wh/mi} & \textbf{Gas mpg} \\
\midrule
\endhead
\bottomrule
\endfoot
Model Y / RAV4 & 19 & 5 & 64.4 & 46.8 & 47.6 & 17.6 & 43 & 17.5 & 10 & 522 & 23.5 \\
Model Y / RAV4 & 50 & 5 & 60.5 & 46.6 & 47.4 & 13.9 & 35 & 14.0 & 9 & 431 & 26.1 \\
Model Y / RAV4 & 77 & 5 & 59.1 & 46.6 & 47.4 & 12.5 & 34 & 12.6 & 9 & 394 & 26.7 \\
Model Y / RAV4 & 100 & 5 & 60.5 & 46.6 & 47.4 & 13.9 & 37 & 14.0 & 9 & 424 & 26.2 \\
Ioniq 5 / Tucson & 19 & 5 & 60.3 & 46.9 & 47.9 & 13.4 & 42 & 13.1 & 11 & 571 & 21.8 \\
Ioniq 5 / Tucson & 50 & 5 & 57.0 & 46.8 & 47.6 & 10.2 & 34 & 10.4 & 10 & 473 & 24.1 \\
Ioniq 5 / Tucson & 77 & 5 & 55.9 & 46.6 & 47.4 & 9.3 & 33 & 9.4 & 9 & 439 & 24.7 \\
Ioniq 5 / Tucson & 100 & 5 & 56.9 & 46.8 & 47.6 & 10.1 & 33 & 10.3 & 10 & 462 & 24.3 \\
R2 / Bronco Sport & 19 & 5 & 62.1 & 46.8 & 47.6 & 15.3 & 40 & 15.3 & 10 & 551 & 20.1 \\
R2 / Bronco Sport & 50 & 5 & 58.4 & 46.6 & 47.4 & 11.8 & 31 & 11.8 & 9 & 453 & 22.4 \\
R2 / Bronco Sport & 77 & 5 & 56.8 & 46.6 & 47.4 & 10.2 & 30 & 10.6 & 9 & 417 & 23.0 \\
R2 / Bronco Sport & 100 & 5 & 58.2 & 46.6 & 47.4 & 11.6 & 30 & 11.8 & 9 & 444 & 22.7 \\
R1T / F-150 & 19 & 5 & 63.5 & 46.3 & 46.9 & 17.2 & 37 & 16.4 & 7 & 761 & 18.3 \\
R1T / F-150 & 50 & 5 & 59.1 & 46.1 & 46.6 & 13.0 & 30 & 12.8 & 6 & 634 & 20.5 \\
R1T / F-150 & 77 & 5 & 57.9 & 46.1 & 46.6 & 11.8 & 28 & 11.7 & 6 & 585 & 21.1 \\
R1T / F-150 & 100 & 5 & 58.9 & 46.1 & 46.6 & 12.8 & 30 & 12.6 & 6 & 622 & 21.0 \\
Lightning / F-150 & 19 & 5 & 66.7 & 46.3 & 46.9 & 20.4 & 33 & 20.1 & 7 & 734 & 18.3 \\
Lightning / F-150 & 50 & 5 & 61.7 & 46.1 & 46.6 & 15.6 & 28 & 15.5 & 6 & 613 & 20.5 \\
Lightning / F-150 & 77 & 5 & 60.1 & 46.1 & 46.6 & 14.0 & 27 & 14.0 & 6 & 561 & 21.1 \\
Lightning / F-150 & 100 & 5 & 61.2 & 46.1 & 46.6 & 15.1 & 27 & 15.0 & 6 & 585 & 21.0 \\
\end{longtable}
\endgroup

\subsubsection*{Travel trailer}
\addcontentsline{toc}{subsubsection}{Travel trailer}

\begingroup\footnotesize
\setlength{\tabcolsep}{3pt}
\begin{longtable}{@{}>{\raggedright\arraybackslash}p{0.201\dimexpr\linewidth-24\tabcolsep\relax}>{\raggedleft\arraybackslash}p{0.052\dimexpr\linewidth-24\tabcolsep\relax}>{\raggedleft\arraybackslash}p{0.075\dimexpr\linewidth-24\tabcolsep\relax}>{\raggedleft\arraybackslash}p{0.052\dimexpr\linewidth-24\tabcolsep\relax}>{\raggedleft\arraybackslash}p{0.052\dimexpr\linewidth-24\tabcolsep\relax}>{\raggedleft\arraybackslash}p{0.090\dimexpr\linewidth-24\tabcolsep\relax}>{\raggedleft\arraybackslash}p{0.090\dimexpr\linewidth-24\tabcolsep\relax}>{\raggedleft\arraybackslash}p{0.075\dimexpr\linewidth-24\tabcolsep\relax}>{\raggedleft\arraybackslash}p{0.090\dimexpr\linewidth-24\tabcolsep\relax}>{\raggedleft\arraybackslash}p{0.082\dimexpr\linewidth-24\tabcolsep\relax}>{\raggedleft\arraybackslash}p{0.075\dimexpr\linewidth-24\tabcolsep\relax}>{\raggedleft\arraybackslash}p{0.067\dimexpr\linewidth-24\tabcolsep\relax}@{}}
\toprule
\textbf{EV / gas rival} & \textbf{°F} & \textbf{mph over} & \textbf{EV h} & \textbf{Gas h} & \textbf{Gas h (15-min stops)} & \textbf{EV extra h} & \textbf{EV stops} & \textbf{EV charging h} & \textbf{Gas stops} & \textbf{EV Wh/mi} & \textbf{Gas mpg} \\
\midrule
\endhead
\bottomrule
\endfoot
R1T / F-150 & 19 & 5 & 77.3 & 46.9 & 47.9 & 30.4 & 61 & 27.5 & 11 & 1260 & 11.9 \\
R1T / F-150 & 50 & 5 & 71.4 & 46.8 & 47.6 & 24.6 & 54 & 22.0 & 10 & 1060 & 13.3 \\
R1T / F-150 & 77 & 5 & 69.1 & 46.6 & 47.4 & 22.5 & 46 & 21.8 & 9 & 970 & 13.7 \\
R1T / F-150 & 100 & 5 & 70.9 & 46.6 & 47.4 & 24.3 & 53 & 21.6 & 9 & 1018 & 13.8 \\
Lightning / F-150 & 19 & 5 & 81.4 & 46.9 & 47.9 & 34.5 & 55 & 32.0 & 11 & 1166 & 11.9 \\
Lightning / F-150 & 50 & 5 & 73.7 & 46.8 & 47.6 & 26.9 & 44 & 26.4 & 10 & 975 & 13.3 \\
Lightning / F-150 & 77 & 5 & 71.1 & 46.6 & 47.4 & 24.5 & 43 & 23.9 & 9 & 895 & 13.7 \\
Lightning / F-150 & 100 & 5 & 72.8 & 46.6 & 47.4 & 26.2 & 43 & 25.5 & 9 & 927 & 13.8 \\
\end{longtable}
\endgroup

\subsection{Nights on the road}

Overnight stops at an 8- and 10-hour daily limit (driving plus stops). Hotel charging, which plans each day again from 100\%, was run at the 10-hour limit for runs at 5 mph over without a trailer or with the travel trailer.

\subsubsection*{No trailer}
\addcontentsline{toc}{subsubsection}{No trailer}

\begingroup\footnotesize
\setlength{\tabcolsep}{3pt}
\begin{longtable}{@{}>{\raggedright\arraybackslash}p{0.301\dimexpr\linewidth-20\tabcolsep\relax}>{\raggedleft\arraybackslash}p{0.053\dimexpr\linewidth-20\tabcolsep\relax}>{\raggedleft\arraybackslash}p{0.075\dimexpr\linewidth-20\tabcolsep\relax}>{\raggedleft\arraybackslash}p{0.068\dimexpr\linewidth-20\tabcolsep\relax}>{\raggedleft\arraybackslash}p{0.075\dimexpr\linewidth-20\tabcolsep\relax}>{\raggedleft\arraybackslash}p{0.075\dimexpr\linewidth-20\tabcolsep\relax}>{\raggedleft\arraybackslash}p{0.083\dimexpr\linewidth-20\tabcolsep\relax}>{\raggedleft\arraybackslash}p{0.090\dimexpr\linewidth-20\tabcolsep\relax}>{\raggedleft\arraybackslash}p{0.090\dimexpr\linewidth-20\tabcolsep\relax}>{\raggedleft\arraybackslash}p{0.090\dimexpr\linewidth-20\tabcolsep\relax}@{}}
\toprule
\textbf{EV / gas rival} & \textbf{°F} & \textbf{mph over} & \textbf{EV, 8 h} & \textbf{Gas, 8 h} & \textbf{EV, 10 h} & \textbf{Gas, 10 h} & \textbf{EV, 10 h + hotel charging} & \textbf{EV h, hotel charging} & \textbf{EV stops, hotel charging} \\
\midrule
\endhead
\bottomrule
\endfoot
Model 3 / 330i & 77 & 0 & 6 & 5 & 5 & 4 & – & – & – \\
Model 3 / 330i & 19 & 5 & 6 & 4 & 5 & 3 & 5 & 50.2 & 29 \\
Model 3 / 330i & 50 & 5 & 6 & 4 & 4 & 3 & 4 & 47.0 & 22 \\
Model 3 / 330i & 77 & 5 & 6 & 4 & 4 & 3 & 4 & 46.3 & 22 \\
Model 3 / 330i & 100 & 5 & 6 & 4 & 5 & 3 & 4 & 47.2 & 24 \\
Model 3 / 330i & 77 & 10 & 5 & 4 & 4 & 3 & – & – & – \\
Model Y / RAV4 & 19 & 5 & 6 & 4 & 5 & 3 & 5 & 51.8 & 32 \\
Model Y / RAV4 & 50 & 5 & 6 & 4 & 5 & 3 & 4 & 48.7 & 26 \\
Model Y / RAV4 & 77 & 5 & 6 & 4 & 4 & 3 & 4 & 47.1 & 23 \\
Model Y / RAV4 & 100 & 5 & 6 & 4 & 5 & 3 & 4 & 48.7 & 25 \\
Ioniq 5 / Tucson & 19 & 5 & 6 & 4 & 5 & 3 & 5 & 50.0 & 33 \\
Ioniq 5 / Tucson & 50 & 5 & 6 & 4 & 4 & 3 & 4 & 46.9 & 26 \\
Ioniq 5 / Tucson & 77 & 5 & 5 & 4 & 4 & 3 & 4 & 46.3 & 25 \\
Ioniq 5 / Tucson & 100 & 5 & 6 & 4 & 4 & 3 & 4 & 46.9 & 26 \\
R2 / Bronco Sport & 19 & 5 & 6 & 4 & 5 & 3 & 5 & 51.6 & 31 \\
R2 / Bronco Sport & 50 & 5 & 6 & 4 & 5 & 3 & 4 & 48.0 & 24 \\
R2 / Bronco Sport & 77 & 5 & 6 & 4 & 4 & 3 & 4 & 47.2 & 23 \\
R2 / Bronco Sport & 100 & 5 & 6 & 4 & 5 & 3 & 4 & 48.0 & 23 \\
R1T (Conserve) / Tacoma & 77 & 0 & 6 & 5 & 4 & 4 & – & – & – \\
R1T (Conserve) / Tacoma & 19 & 5 & 6 & 4 & 5 & 3 & 4 & 48.8 & 23 \\
R1T (Conserve) / Tacoma & 50 & 5 & 6 & 4 & 4 & 3 & 4 & 46.6 & 18 \\
R1T (Conserve) / Tacoma & 77 & 5 & 6 & 4 & 4 & 3 & 4 & 45.6 & 17 \\
R1T (Conserve) / Tacoma & 100 & 5 & 6 & 4 & 4 & 3 & 4 & 46.6 & 19 \\
R1T (Conserve) / Tacoma & 77 & 10 & 5 & 4 & 4 & 3 & – & – & – \\
R1T (All-Purpose) / Tacoma & 77 & 0 & 6 & 5 & 5 & 4 & – & – & – \\
R1T (All-Purpose) / Tacoma & 19 & 5 & 7 & 4 & 5 & 3 & 5 & 52.4 & 28 \\
R1T (All-Purpose) / Tacoma & 50 & 5 & 6 & 4 & 5 & 3 & 4 & 48.5 & 24 \\
R1T (All-Purpose) / Tacoma & 77 & 5 & 6 & 4 & 5 & 3 & 4 & 48.4 & 23 \\
R1T (All-Purpose) / Tacoma & 100 & 5 & 6 & 4 & 5 & 3 & 4 & 48.2 & 23 \\
R1T (All-Purpose) / Tacoma & 77 & 10 & 6 & 4 & 5 & 3 & – & – & – \\
Lightning / F-150 & 19 & 5 & 7 & 4 & 6 & 3 & 5 & 56.6 & 30 \\
Lightning / F-150 & 50 & 5 & 6 & 4 & 5 & 3 & 5 & 53.2 & 26 \\
Lightning / F-150 & 77 & 5 & 6 & 4 & 5 & 3 & 5 & 50.8 & 23 \\
Lightning / F-150 & 100 & 5 & 6 & 4 & 5 & 3 & 5 & 51.5 & 22 \\
\end{longtable}
\endgroup

\subsubsection*{Teardrop}
\addcontentsline{toc}{subsubsection}{Teardrop}

\begingroup\footnotesize
\setlength{\tabcolsep}{3pt}
\begin{longtable}{@{}>{\raggedright\arraybackslash}p{0.225\dimexpr\linewidth-20\tabcolsep\relax}>{\raggedleft\arraybackslash}p{0.058\dimexpr\linewidth-20\tabcolsep\relax}>{\raggedleft\arraybackslash}p{0.083\dimexpr\linewidth-20\tabcolsep\relax}>{\raggedleft\arraybackslash}p{0.075\dimexpr\linewidth-20\tabcolsep\relax}>{\raggedleft\arraybackslash}p{0.083\dimexpr\linewidth-20\tabcolsep\relax}>{\raggedleft\arraybackslash}p{0.083\dimexpr\linewidth-20\tabcolsep\relax}>{\raggedleft\arraybackslash}p{0.092\dimexpr\linewidth-20\tabcolsep\relax}>{\raggedleft\arraybackslash}p{0.100\dimexpr\linewidth-20\tabcolsep\relax}>{\raggedleft\arraybackslash}p{0.100\dimexpr\linewidth-20\tabcolsep\relax}>{\raggedleft\arraybackslash}p{0.100\dimexpr\linewidth-20\tabcolsep\relax}@{}}
\toprule
\textbf{EV / gas rival} & \textbf{°F} & \textbf{mph over} & \textbf{EV, 8 h} & \textbf{Gas, 8 h} & \textbf{EV, 10 h} & \textbf{Gas, 10 h} & \textbf{EV, 10 h + hotel charging} & \textbf{EV h, hotel charging} & \textbf{EV stops, hotel charging} \\
\midrule
\endhead
\bottomrule
\endfoot
Model Y / RAV4 & 19 & 5 & 8 & 5 & 6 & 4 & – & – & – \\
Model Y / RAV4 & 50 & 5 & 7 & 5 & 6 & 4 & – & – & – \\
Model Y / RAV4 & 77 & 5 & 7 & 5 & 5 & 4 & – & – & – \\
Model Y / RAV4 & 100 & 5 & 7 & 5 & 6 & 4 & – & – & – \\
Ioniq 5 / Tucson & 19 & 5 & 7 & 5 & 6 & 4 & – & – & – \\
Ioniq 5 / Tucson & 50 & 5 & 7 & 5 & 5 & 4 & – & – & – \\
Ioniq 5 / Tucson & 77 & 5 & 6 & 5 & 5 & 4 & – & – & – \\
Ioniq 5 / Tucson & 100 & 5 & 7 & 5 & 5 & 4 & – & – & – \\
R2 / Bronco Sport & 19 & 5 & 7 & 5 & 6 & 4 & – & – & – \\
R2 / Bronco Sport & 50 & 5 & 7 & 5 & 5 & 4 & – & – & – \\
R2 / Bronco Sport & 77 & 5 & 7 & 5 & 5 & 4 & – & – & – \\
R2 / Bronco Sport & 100 & 5 & 7 & 5 & 5 & 4 & – & – & – \\
R1T / F-150 & 19 & 5 & 8 & 5 & 6 & 4 & – & – & – \\
R1T / F-150 & 50 & 5 & 7 & 5 & 5 & 4 & – & – & – \\
R1T / F-150 & 77 & 5 & 7 & 5 & 5 & 4 & – & – & – \\
R1T / F-150 & 100 & 5 & 7 & 5 & 5 & 4 & – & – & – \\
Lightning / F-150 & 19 & 5 & 8 & 5 & 6 & 4 & – & – & – \\
Lightning / F-150 & 50 & 5 & 7 & 5 & 6 & 4 & – & – & – \\
Lightning / F-150 & 77 & 5 & 7 & 5 & 6 & 4 & – & – & – \\
Lightning / F-150 & 100 & 5 & 7 & 5 & 6 & 4 & – & – & – \\
\end{longtable}
\endgroup

\subsubsection*{Travel trailer}
\addcontentsline{toc}{subsubsection}{Travel trailer}

\begingroup\footnotesize
\setlength{\tabcolsep}{3pt}
\begin{longtable}{@{}>{\raggedright\arraybackslash}p{0.225\dimexpr\linewidth-20\tabcolsep\relax}>{\raggedleft\arraybackslash}p{0.058\dimexpr\linewidth-20\tabcolsep\relax}>{\raggedleft\arraybackslash}p{0.083\dimexpr\linewidth-20\tabcolsep\relax}>{\raggedleft\arraybackslash}p{0.075\dimexpr\linewidth-20\tabcolsep\relax}>{\raggedleft\arraybackslash}p{0.083\dimexpr\linewidth-20\tabcolsep\relax}>{\raggedleft\arraybackslash}p{0.083\dimexpr\linewidth-20\tabcolsep\relax}>{\raggedleft\arraybackslash}p{0.092\dimexpr\linewidth-20\tabcolsep\relax}>{\raggedleft\arraybackslash}p{0.100\dimexpr\linewidth-20\tabcolsep\relax}>{\raggedleft\arraybackslash}p{0.100\dimexpr\linewidth-20\tabcolsep\relax}>{\raggedleft\arraybackslash}p{0.100\dimexpr\linewidth-20\tabcolsep\relax}@{}}
\toprule
\textbf{EV / gas rival} & \textbf{°F} & \textbf{mph over} & \textbf{EV, 8 h} & \textbf{Gas, 8 h} & \textbf{EV, 10 h} & \textbf{Gas, 10 h} & \textbf{EV, 10 h + hotel charging} & \textbf{EV h, hotel charging} & \textbf{EV stops, hotel charging} \\
\midrule
\endhead
\bottomrule
\endfoot
R1T / F-150 & 19 & 5 & 9 & 5 & 7 & 4 & 7 & 73.4 & 55 \\
R1T / F-150 & 50 & 5 & 8 & 5 & 7 & 4 & 6 & 68.2 & 48 \\
R1T / F-150 & 77 & 5 & 8 & 5 & 6 & 4 & 6 & 65.0 & 38 \\
R1T / F-150 & 100 & 5 & 8 & 5 & 7 & 4 & 6 & 67.1 & 43 \\
Lightning / F-150 & 19 & 5 & 10 & 5 & 8 & 4 & 7 & 77.0 & 51 \\
Lightning / F-150 & 50 & 5 & 9 & 5 & 7 & 4 & 7 & 69.9 & 39 \\
Lightning / F-150 & 77 & 5 & 8 & 5 & 7 & 4 & 6 & 66.4 & 38 \\
Lightning / F-150 & 100 & 5 & 9 & 5 & 7 & 4 & 6 & 68.4 & 39 \\
\end{longtable}
\endgroup

\subsection{Energy and fuel costs}

Energy bought (battery energy, including pack preconditioning, divided by 0.90) and gasoline burned, priced at AAA averages as of December 13, 2026 where each is used along the route (section 2.7). The break-even price is the charging price at which both would cost the same.

\subsubsection*{No trailer}
\addcontentsline{toc}{subsubsection}{No trailer}

\begingroup\footnotesize
\setlength{\tabcolsep}{3pt}
\begin{longtable}{@{}>{\raggedright\arraybackslash}p{0.313\dimexpr\linewidth-18\tabcolsep\relax}>{\raggedleft\arraybackslash}p{0.061\dimexpr\linewidth-18\tabcolsep\relax}>{\raggedleft\arraybackslash}p{0.087\dimexpr\linewidth-18\tabcolsep\relax}>{\raggedleft\arraybackslash}p{0.104\dimexpr\linewidth-18\tabcolsep\relax}>{\raggedleft\arraybackslash}p{0.078\dimexpr\linewidth-18\tabcolsep\relax}>{\raggedleft\arraybackslash}p{0.078\dimexpr\linewidth-18\tabcolsep\relax}>{\raggedleft\arraybackslash}p{0.087\dimexpr\linewidth-18\tabcolsep\relax}>{\raggedleft\arraybackslash}p{0.087\dimexpr\linewidth-18\tabcolsep\relax}>{\raggedleft\arraybackslash}p{0.104\dimexpr\linewidth-18\tabcolsep\relax}@{}}
\toprule
\textbf{Pair} & \textbf{°F} & \textbf{mph over} & \textbf{EV kWh bought} & \textbf{EV cost} & \textbf{Gas gal} & \textbf{Gas cost} & \textbf{EV extra} & \textbf{Break-even (\$/kWh)} \\
\midrule
\endhead
\bottomrule
\endfoot
Ioniq 5 / Tucson & 19 & 5 & 1,641 & \$670 & 119 & \$427 & +\$243 & 0.26 \\
Ioniq 5 / Tucson & 50 & 5 & 1,349 & \$551 & 107 & \$384 & +\$167 & 0.28 \\
Ioniq 5 / Tucson & 77 & 5 & 1,270 & \$519 & 105 & \$374 & +\$144 & 0.29 \\
Ioniq 5 / Tucson & 100 & 5 & 1,293 & \$528 & 106 & \$379 & +\$149 & 0.29 \\
R1T (Conserve) / Tacoma & 19 & 5 & 2,016 & \$823 & 156 & \$557 & +\$266 & 0.28 \\
R1T (Conserve) / Tacoma & 50 & 5 & 1,653 & \$675 & 140 & \$498 & +\$177 & 0.30 \\
R1T (Conserve) / Tacoma & 77 & 5 & 1,561 & \$638 & 135 & \$483 & +\$155 & 0.31 \\
R1T (Conserve) / Tacoma & 100 & 5 & 1,582 & \$646 & 135 & \$484 & +\$163 & 0.31 \\
R1T (Conserve) / Tacoma & 77 & 0 & 1,447 & \$591 & 126 & \$450 & +\$141 & 0.31 \\
R1T (Conserve) / Tacoma & 77 & 10 & 1,683 & \$687 & 145 & \$519 & +\$168 & 0.31 \\
R2 / Bronco Sport & 19 & 5 & 1,634 & \$667 & 137 & \$488 & +\$179 & 0.30 \\
R2 / Bronco Sport & 50 & 5 & 1,338 & \$547 & 122 & \$438 & +\$109 & 0.33 \\
R2 / Bronco Sport & 77 & 5 & 1,259 & \$514 & 119 & \$425 & +\$90 & 0.34 \\
R2 / Bronco Sport & 100 & 5 & 1,283 & \$524 & 120 & \$427 & +\$97 & 0.33 \\
Model 3 / 330i & 19 & 5 & 1,294 & \$529 & 103 & \$369 & +\$160 & 0.28 \\
Model 3 / 330i & 50 & 5 & 1,048 & \$428 & 94 & \$335 & +\$93 & 0.32 \\
Model 3 / 330i & 77 & 5 & 986 & \$403 & 92 & \$329 & +\$74 & 0.33 \\
Model 3 / 330i & 100 & 5 & 1,020 & \$417 & 94 & \$337 & +\$80 & 0.33 \\
Model 3 / 330i & 77 & 0 & 920 & \$376 & 89 & \$321 & +\$56 & 0.35 \\
Model 3 / 330i & 77 & 10 & 1,056 & \$431 & 95 & \$339 & +\$92 & 0.32 \\
Model Y / RAV4 & 19 & 5 & 1,430 & \$584 & 111 & \$397 & +\$187 & 0.28 \\
Model Y / RAV4 & 50 & 5 & 1,165 & \$476 & 100 & \$357 & +\$119 & 0.31 \\
Model Y / RAV4 & 77 & 5 & 1,094 & \$447 & 97 & \$347 & +\$100 & 0.32 \\
Model Y / RAV4 & 100 & 5 & 1,124 & \$459 & 98 & \$352 & +\$107 & 0.31 \\
Lightning / F-150 & 19 & 5 & 2,518 & \$1,027 & 162 & \$580 & +\$447 & 0.23 \\
Lightning / F-150 & 50 & 5 & 2,065 & \$842 & 145 & \$516 & +\$326 & 0.25 \\
Lightning / F-150 & 77 & 5 & 1,939 & \$791 & 140 & \$499 & +\$292 & 0.26 \\
Lightning / F-150 & 100 & 5 & 1,938 & \$791 & 139 & \$497 & +\$294 & 0.26 \\
\end{longtable}
\endgroup

\subsubsection*{Teardrop}
\addcontentsline{toc}{subsubsection}{Teardrop}

\begingroup\footnotesize
\setlength{\tabcolsep}{3pt}
\begin{longtable}{@{}>{\raggedright\arraybackslash}p{0.255\dimexpr\linewidth-18\tabcolsep\relax}>{\raggedleft\arraybackslash}p{0.066\dimexpr\linewidth-18\tabcolsep\relax}>{\raggedleft\arraybackslash}p{0.094\dimexpr\linewidth-18\tabcolsep\relax}>{\raggedleft\arraybackslash}p{0.113\dimexpr\linewidth-18\tabcolsep\relax}>{\raggedleft\arraybackslash}p{0.085\dimexpr\linewidth-18\tabcolsep\relax}>{\raggedleft\arraybackslash}p{0.085\dimexpr\linewidth-18\tabcolsep\relax}>{\raggedleft\arraybackslash}p{0.094\dimexpr\linewidth-18\tabcolsep\relax}>{\raggedleft\arraybackslash}p{0.094\dimexpr\linewidth-18\tabcolsep\relax}>{\raggedleft\arraybackslash}p{0.113\dimexpr\linewidth-18\tabcolsep\relax}@{}}
\toprule
\textbf{Pair} & \textbf{°F} & \textbf{mph over} & \textbf{EV kWh bought} & \textbf{EV cost} & \textbf{Gas gal} & \textbf{Gas cost} & \textbf{EV extra} & \textbf{Break-even (\$/kWh)} \\
\midrule
\endhead
\bottomrule
\endfoot
Ioniq 5 / Tucson & 19 & 5 & 1,870 & \$765 & 134 & \$479 & +\$287 & 0.26 \\
Ioniq 5 / Tucson & 50 & 5 & 1,540 & \$630 & 121 & \$432 & +\$198 & 0.28 \\
Ioniq 5 / Tucson & 77 & 5 & 1,455 & \$595 & 118 & \$423 & +\$173 & 0.29 \\
Ioniq 5 / Tucson & 100 & 5 & 1,486 & \$608 & 120 & \$430 & +\$178 & 0.29 \\
R1T / F-150 & 19 & 5 & 2,525 & \$1,033 & 159 & \$569 & +\$464 & 0.23 \\
R1T / F-150 & 50 & 5 & 2,077 & \$850 & 142 & \$509 & +\$341 & 0.24 \\
R1T / F-150 & 77 & 5 & 1,967 & \$805 & 138 & \$494 & +\$311 & 0.25 \\
R1T / F-150 & 100 & 5 & 1,994 & \$816 & 138 & \$497 & +\$319 & 0.25 \\
R2 / Bronco Sport & 19 & 5 & 1,813 & \$742 & 145 & \$518 & +\$224 & 0.29 \\
R2 / Bronco Sport & 50 & 5 & 1,482 & \$607 & 130 & \$466 & +\$140 & 0.32 \\
R2 / Bronco Sport & 77 & 5 & 1,399 & \$573 & 127 & \$455 & +\$118 & 0.33 \\
R2 / Bronco Sport & 100 & 5 & 1,432 & \$586 & 128 & \$460 & +\$126 & 0.32 \\
Model Y / RAV4 & 19 & 5 & 1,716 & \$702 & 124 & \$444 & +\$258 & 0.26 \\
Model Y / RAV4 & 50 & 5 & 1,402 & \$574 & 112 & \$400 & +\$173 & 0.29 \\
Model Y / RAV4 & 77 & 5 & 1,321 & \$541 & 109 & \$391 & +\$150 & 0.30 \\
Model Y / RAV4 & 100 & 5 & 1,358 & \$556 & 111 & \$398 & +\$158 & 0.29 \\
Lightning / F-150 & 19 & 5 & 2,428 & \$993 & 159 & \$569 & +\$424 & 0.23 \\
Lightning / F-150 & 50 & 5 & 2,000 & \$818 & 142 & \$509 & +\$309 & 0.26 \\
Lightning / F-150 & 77 & 5 & 1,882 & \$770 & 138 & \$494 & +\$276 & 0.26 \\
Lightning / F-150 & 100 & 5 & 1,898 & \$776 & 138 & \$497 & +\$280 & 0.26 \\
\end{longtable}
\endgroup

\subsubsection*{Travel trailer}
\addcontentsline{toc}{subsubsection}{Travel trailer}

\begingroup\footnotesize
\setlength{\tabcolsep}{3pt}
\begin{longtable}{@{}>{\raggedright\arraybackslash}p{0.255\dimexpr\linewidth-18\tabcolsep\relax}>{\raggedleft\arraybackslash}p{0.066\dimexpr\linewidth-18\tabcolsep\relax}>{\raggedleft\arraybackslash}p{0.094\dimexpr\linewidth-18\tabcolsep\relax}>{\raggedleft\arraybackslash}p{0.113\dimexpr\linewidth-18\tabcolsep\relax}>{\raggedleft\arraybackslash}p{0.085\dimexpr\linewidth-18\tabcolsep\relax}>{\raggedleft\arraybackslash}p{0.085\dimexpr\linewidth-18\tabcolsep\relax}>{\raggedleft\arraybackslash}p{0.094\dimexpr\linewidth-18\tabcolsep\relax}>{\raggedleft\arraybackslash}p{0.094\dimexpr\linewidth-18\tabcolsep\relax}>{\raggedleft\arraybackslash}p{0.113\dimexpr\linewidth-18\tabcolsep\relax}@{}}
\toprule
\textbf{Pair} & \textbf{°F} & \textbf{mph over} & \textbf{EV kWh bought} & \textbf{EV cost} & \textbf{Gas gal} & \textbf{Gas cost} & \textbf{EV extra} & \textbf{Break-even (\$/kWh)} \\
\midrule
\endhead
\bottomrule
\endfoot
R1T / F-150 & 19 & 5 & 4,099 & \$1,677 & 245 & \$878 & +\$799 & 0.21 \\
R1T / F-150 & 50 & 5 & 3,384 & \$1,385 & 219 & \$785 & +\$599 & 0.23 \\
R1T / F-150 & 77 & 5 & 3,198 & \$1,309 & 212 & \$760 & +\$548 & 0.24 \\
R1T / F-150 & 100 & 5 & 3,199 & \$1,309 & 211 & \$756 & +\$553 & 0.24 \\
Lightning / F-150 & 19 & 5 & 3,801 & \$1,554 & 245 & \$878 & +\$676 & 0.23 \\
Lightning / F-150 & 50 & 5 & 3,133 & \$1,281 & 219 & \$785 & +\$496 & 0.25 \\
Lightning / F-150 & 77 & 5 & 2,957 & \$1,209 & 212 & \$760 & +\$449 & 0.26 \\
Lightning / F-150 & 100 & 5 & 2,947 & \$1,205 & 211 & \$756 & +\$450 & 0.26 \\
\end{longtable}
\endgroup

\section{Model details}

This appendix gives everything needed to reproduce the gasoline model and the day splits without the code.

\subsection{Route}

The route is the fastest road route from San Francisco (37.7749, −122.4194) to New York (40.7128, −74.0060) from an OSRM server on OpenStreetMap roads, cut into 2 km chunks. Each chunk carries its distance, travel time at posted speeds, ascent, descent and mean elevation from a digital elevation model, and the share of distance on fast roads. The run's speed offset is added on fast roads only; towing caps fast-road speed at 65 mph.

\subsection{Road load (both vehicles)}

Work at the wheels over a chunk of length d is rolling resistance, aerodynamic drag and climbing, less a share of descent energy recovered by coasting:

\[ W = C_{rr}\,m g d + \tfrac{1}{2}\rho(T,h)\,C_dA \sum v^2\,\Delta d + m g h_{\mathrm{up}} - 0.9\,\min\!\left[\,m g h_{\mathrm{down}},\; 0.6\,s_{\mathrm{down}}\,W_{\mathrm{road}}\right] \]

Air density falls with temperature and elevation, \(\rho(T,h) = 1.204 \times \frac{293.15}{273.15 + T} \times (1 - 2.25577\times10^{-5}\,h)^{5.25588}\)\textasciitilde kg/m\(^3\), with T in °C and h the elevation in metres; the second factor is the standard atmosphere's pressure ratio. The gas vehicle uses each chunk's mean elevation; the EV planner uses the elevation along each part of the route. The elevation term was added in model 1.15.0 (earlier versions used sea-level density); it cuts drag by about 17\% at 1,500 m (4,900 ft) and 26\% at 2,500 m (8,200 ft). Version 1.16.0 changed only dated trips, which this study does not use. The 0.9 and 0.6 factors are the planner's coasting recovery and coasting share; \(W_{\mathrm{road}}\) is the rolling and drag work, and \(s_{\mathrm{down}}\) is the descent's share of the chunk's total climb and descent. The gas vehicle recovers nothing beyond coasting (no regenerative braking). W is floored at zero.

\subsection{Gasoline fuel (Willans line)}

Fuel power is a fixed friction and idle load plus wheel power at 36\% marginal efficiency (engine about 40\% × transmission about 90\%):

\[ P_{\mathrm{fuel}} = a + \frac{P_{\mathrm{wheel}}}{0.36} \]

The constant a is fitted per vehicle so that steady driving at 65 mph (105 km/h) on flat ground at 68 °F (20 °C) burns exactly the EPA highway figure, at 33.7 kWh per gallon. Over a chunk of duration t, fuel energy is:

\[ E_{\mathrm{fuel}} = \frac{a\,t}{c(T)} + \frac{W/c(T) + P_{\mathrm{ac}}\,t}{0.36} \]

\(c(T)\) is the planner's cold-efficiency factor, the same drivetrain penalty applied to the EVs. \(P_{\mathrm{ac}}\) is the planner's air-conditioning load, applied above 75 °F (24 °C); cabin heating is free.

\subsection{Gasoline vehicle parameters}

Mass includes 100 kg for driver and cargo, as the EV profiles do. Drag area and rolling resistance are estimates where no figure is published.

\begingroup\footnotesize

\begin{longtable}{@{}>{\raggedright\arraybackslash}p{0.451\dimexpr\linewidth-12\tabcolsep\relax}>{\raggedleft\arraybackslash}p{0.118\dimexpr\linewidth-12\tabcolsep\relax}>{\raggedleft\arraybackslash}p{0.098\dimexpr\linewidth-12\tabcolsep\relax}>{\raggedleft\arraybackslash}p{0.118\dimexpr\linewidth-12\tabcolsep\relax}>{\raggedleft\arraybackslash}p{0.118\dimexpr\linewidth-12\tabcolsep\relax}>{\raggedleft\arraybackslash}p{0.098\dimexpr\linewidth-12\tabcolsep\relax}@{}}
\toprule
\textbf{Vehicle} & \textbf{EPA highway} & \textbf{Mass} & \textbf{Drag area CdA} & \textbf{Rolling resistance Crr} & \textbf{Tank} \\
\midrule
\endhead
\bottomrule
\endfoot
BMW 330i xDrive (2024) & 33 mpg & 1,790 kg & 0.57 m² & 0.0100 & 15.6 gal \\
Toyota RAV4 AWD (2025) & 33 mpg & 1,710 kg & 0.86 m² & 0.0100 & 14.5 gal \\
Hyundai Tucson AWD (2025) & 30 mpg & 1,740 kg & 0.86 m² & 0.0100 & 14.3 gal \\
Ford Bronco Sport Badlands 2.0 (2025) & 27 mpg & 1,828 kg & 1.10 m² & 0.0105 & 16.0 gal \\
Toyota Tacoma 4WD 2.4T (2025) & 24 mpg & 2,100 kg & 1.30 m² & 0.0110 & 21.1 gal \\
Ford F-150 3.5 EcoBoost 4WD (2025) & 24 mpg & 2,370 kg & 1.50 m² & 0.0105 & 26.0 gal \\
\end{longtable}
\endgroup

\subsection{Trailers}

Both vehicles take the same trailer: its mass and drag area are added, and rolling resistance becomes the mass-weighted mean of vehicle and trailer. The teardrop's drag area is a fixed preset. The travel trailer's comes from its size and front shape: 0.46 m² plus 0.163 × a shape factor × the face area, where the face is 0.9 × width × (height − ground clearance). For a typical flat-fronted travel trailer 2.44 m wide and 3.2 m tall with 0.50 m of clearance, that is 1.43 m². The planner fitted this to five owner-logged rigs, each within about 15\%; the first version of this paper used a fixed 1.20 m².

\begingroup\footnotesize

\begin{longtable}{@{}>{\raggedright\arraybackslash}p{0.311\dimexpr\linewidth-8\tabcolsep\relax}>{\raggedleft\arraybackslash}p{0.365\dimexpr\linewidth-8\tabcolsep\relax}>{\raggedleft\arraybackslash}p{0.162\dimexpr\linewidth-8\tabcolsep\relax}>{\raggedleft\arraybackslash}p{0.162\dimexpr\linewidth-8\tabcolsep\relax}@{}}
\toprule
\textbf{Trailer} & \textbf{Mass} & \textbf{Added drag area} & \textbf{Rolling resistance} \\
\midrule
\endhead
\bottomrule
\endfoot
Teardrop & 700 kg (about 1,540 lb) & 0.35 m² & 0.010 \\
Travel trailer & 2,700 kg (about 5,950 lb) & 1.43 m² & 0.010 \\
\end{longtable}
\endgroup

\subsection{Refueling}

\begin{enumerate}
\def\labelenumi{\arabic{enumi}.}
\tightlist
\item
  Stations are OpenStreetMap \texttt{amenity=fuel} points and areas within 1 km of the route line, placed at their distance along it.
\item
  The vehicle leaves with a full tank. Usable fuel is 85\% of the tank, keeping a 15\% reserve.
\item
  When the fuel to the destination exceeds what is left, the vehicle stops at the farthest station it can reach within the usable fuel, and fills up.
\item
  Each stop adds 10 minutes (15 in the second total).
\end{enumerate}

\subsection{EV planning}

EVs use the \href{https://evroadtripplanner.com}{evroadtripplanner.com} planner with each vehicle's public profile: usable battery, highway consumption calibrated to the EPA label, the same road-load terms as B.2 (with regenerative braking), cabin heating and cooling with or without a heat pump, the cold-efficiency factor, and a state-of-charge charging curve. The planner searches real DC fast chargers the vehicle can use for the fastest feasible plan, leaving at 90\% with a 10\% arrival reserve. Each stop adds 5 minutes to the charging time. Superchargers that the US Department of Energy's Alternative Fuels Data Center marks ``Open to Teslas only'' count as a Tesla-only connector, so the five non-Tesla EVs can't use them, even with a NACS port or adapter.

\textbf{Changes since the first version.} The first version of this paper used model 1.16.0. Version 1.20.0 changes two things that move these results. Travel-trailer drag now comes from the trailer's size and shape (B.6), 1.43 m² instead of 1.20 m², which slows both towing vehicles and widens the travel-trailer gaps by 3--5 hours. And Superchargers open to Teslas only, about 1,000 of some 3,700 US sites, are no longer offered to other EVs. That leaves the Teslas unchanged and adds up to 1.5 hours to the other EVs' gaps without a trailer, most in the cold (the Lightning at 19 °F). Model 1.16.1 (lower air density with elevation) is used in section 3.6.

\subsection{Daily limits}

The trip is a timeline of drives and stops. Days are filled in order up to the limit (8 or 10 hours, counting driving and stops):

\begin{enumerate}
\def\labelenumi{\arabic{enumi}.}
\tightlist
\item
  An item that fits within the day's remaining time, plus 2 minutes of slack, goes in that day.
\item
  A stop that does not fit starts the next day.
\item
  A drive that does not fit is split: the part that fits ends the day, and the rest starts the next.
\item
  A final day of 2 minutes or less is merged into the day before.
\end{enumerate}

Nights are the number of days minus one. For hotel charging, the EV is planned again each morning from the previous night's stopping point at 100\% charge (the first day leaves at 90\%), and the first day of each new plan becomes the next day.

\end{document}